\documentclass[journal]{IEEEtran}

\usepackage{amsmath}
\usepackage{amssymb}
\usepackage{etoolbox}
\usepackage{xcolor}
\usepackage{soul}
\usepackage{graphicx}
\usepackage{booktabs}
\usepackage{multirow}
\usepackage{array}
\usepackage{float}
\usepackage{enumitem} %
\usepackage{cite}
\AtBeginEnvironment{table}{\fontsize{8}{9.5}\selectfont}
\AtBeginEnvironment{table*}{\fontsize{8}{9.5}\selectfont}
\setlist{nosep,leftmargin=*}

\normalsize

\AtBeginEnvironment{equation}{%
  \small
  \let\qquad\quad
  \thinmuskip=2mu
  \medmuskip=3mu
  \thickmuskip=4mu
}

\title{Physics-Guided Wind Power Forecasting With Causal State Reconstruction Under Structured SCADA Outages}

\author{Md~Rezwan~Parvez,~\IEEEmembership{Member,~IEEE},
        Hamed~Moayyed,~\IEEEmembership{Member,~IEEE}, Ahmed Abdelaziz Elsayed,~\IEEEmembership{Member,~IEEE},
        and~Hussein~Abdeltawab,~\IEEEmembership{Senior Member,~IEEE}%

}

\makeatletter
\renewcommand{\section}{\@startsection{section}{1}{\z@}%
  {-0.9ex plus -0.3ex minus -0.2ex}%
  {0.3ex plus 0.2ex minus 0.1ex}%
  {\centering\normalfont\normalsize\bfseries}}
\renewcommand{\subsection}{\@startsection{subsection}{2}{0.75\parindent}%
  {-0.8ex plus -0.3ex minus -0.2ex}%
  {0.25ex plus .2ex minus .1ex}%
  {\normalfont\normalsize\itshape}}
\renewcommand{\subsubsection}{\@startsection{subsubsection}{3}{0.75\parindent}%
  {-0.6ex plus -0.2ex minus -0.1ex}%
  {0.2ex plus .2ex minus .1ex}%
  {\normalfont\normalsize\itshape}}

\makeatother

\usepackage[hidelinks]{hyperref}
\hypersetup{
  pdftitle={Physics-Guided Wind Power Forecasting With Causal State Reconstruction Under Structured SCADA Outages},
  pdfauthor={Md Rezwan Parvez, Hamed Moayyed, Ahmed Abdelaziz Elsayed, Hussein Abdeltawab},
  pdfsubject={Main manuscript and supplementary material}
}

\begin{document}
\maketitle

\begin{abstract}
Prolonged outages in supervisory control and data acquisition (SCADA)
streams remove the recent turbine-level observations required by
data-driven wind power forecasters and limit the effectiveness of
conventional imputation during extended data gaps. This paper proposes
a physics-guided framework that exploits spatial information to
compensate for missing temporal observations. Because inter-turbine
wake interactions persist despite missing measurements, a
differentiable Jensen--Park wake operator uses available observations
to generate direction-dependent, causal power estimates. Since these
estimates are approximate, a physics-guided Kalman filter combines
them with temporal predictions and available measurements through
uncertainty-weighted updates to reconstruct missing power states and
reduce measurement-noise effects. As reconstruction quality varies
with gap duration and wake conditions, an adaptive reliability gate
combines reconstructed and causally forward-filled inputs to limit
reliance on uncertain estimates and outdated observations. To capture
inter-turbine dependencies beyond those represented by wake physics,
a dual physical--data-driven graph combines wake interactions with
learned spatial relationships. To account for variations in input
confidence over time, a reliability-weighted causal temporal encoder
reduces the influence of low-confidence time steps on multi-horizon
forecasts. Evaluation on 18~months of operational data from a
42-turbine farm under random, block, and whole-turbine outages with
missingness rates up to 80\% demonstrates consistent reductions in
forecasting error relative to the strongest imputation-based
benchmark under structured outages across all evaluated horizons.

\end{abstract}


\section{Introduction}
\label{sec:introduction}
\IEEEPARstart{T}{he} increasing penetration of wind generation places
greater demands on the accuracy and reliability of wind power
forecasts for unit commitment, reserve allocation, and intraday market
operations~\cite{ummels2007,pinson2013,zhang2014review}. Within a wind
farm, turbine-level forecasts capture heterogeneous behavior associated
with wake interactions and operating states and support farm-level
estimation, condition monitoring, and production-loss assessment.
Such forecasts typically depend on recent turbine-level observations.
Operational SCADA records, however, are interrupted by sensor faults,
communication failures, and turbine outages that can persist for
hours or days. Prolonged gaps remove turbine-specific temporal
information and increase reliance on uncertain reconstructions.
Excluding affected turbines can also compromise the completeness
of farm-level estimates. Early forecasting approaches used statistical
time-series models to exploit spatial
correlation~\cite{damousis2004,louka2008} and probabilistic
formulations to quantify forecast uncertainty~\cite{tastu2014,wan2017}.
Greater data availability and computing capacity subsequently
supported the adoption of deep learning. Recurrent and convolutional
networks~\cite{khodayar2017,lin2020} and attention-based
models~\cite{zhou2021informer} have improved the modeling of
temporal dependencies.

Given the strong coupling among the power outputs of neighbouring turbines, spatio-temporal modelling approaches originally developed for traffic and sensor networks~\cite{yu2018stgcn} have been adapted for wind power forecasting. In particular, graph-based methods have demonstrated state-of-the-art predictive performance at both turbine and wind-farm scales~\cite{khodayar2019,bentsen2023,chen2024}. A common feature of these approaches is their dependence, at inference time, on a complete and regularly sampled temporal window of recent turbine-level observations. In SCADA systems of wind-farms, sensor failures, communication failures, and maintenance cause widespread missing data~\cite{tautzweinert2017}. These data gaps are typically structured rather than random, such as multi-hour channel gaps or day-long turbine outages, and are correlated with the forecast quantities~\cite{tawn2020}. The severity of the problem is illustrated by the operational dataset
used in this work, in which 71.7\% of turbine power entries are
missing from the native record, consistent with the extensive
missingness reported for operational SCADA data~\cite{tawn2020}.

Missing observations are often reconstructed before forecasting.
Beyond forward filling and interpolation, learning-based imputation has advanced considerably, including recurrent architectures with decay mechanisms~\cite{che2018}, adversarial imputation networks~\cite{yoon2018gain}, and bidirectional recurrent imputation~\cite{cao2018brits}. Energy-specific variants employ generative adversarial networks for wind power series~\cite{fan2021}, context encoders for wind farm SCADA channels~\cite{liao2022}, and adversarial imputation for solar
data~\cite{zhang2021solargan}. These methods, however, derive their estimates predominantly from the temporal correlation structure of the affected series: when an outage extends over many hours, the temporal information within the gap is unrecoverable, and imputation degenerates toward an uninformative fill between distant endpoints. Bidirectional methods pose the further difficulty of using future observations, which violates the causality required in operational forecasting.

Recent forecasting methods accommodate incomplete inputs through joint modeling of features and targets under a fully conditional specification~\cite{wen2024ijf} and missingness-dependent bias adaptation in quantile regression~\cite{wen2024energy}. Other approaches impute missing observations using forecast outputs~\cite{meng2026,chen2025tii} or apply generative augmentation before training physics-informed surrogates~\cite{wu2023cmes}. Feature-adaptive robust forecasting models adjust their parameters to the available inputs and have demonstrated improved accuracy over imputation-based methods during prolonged outages~\cite{stratigakos2026}. Spatial approaches incorporate farm geometry and power similarities through Laplacian-eigenmap-based neighbor weighting~\cite{pierrot2025} or accommodate irregular observations through data-driven graphs~\cite{bentsen2023unified}. Masked attention has also been applied to condition monitoring with incomplete SCADA data~\cite{xu2025m2stgn}. %

What long outages do not remove is the spatial information carried by neighboring turbines and meteorological masts, whose relationship to the affected turbine is governed by well-understood wake physics. Engineering wake models such as the Jensen--Park formulation~\cite{jensen1983,katic1986} and its Gaussian refinements~\cite{bastankhah2014} describe direction-dependent velocity deficits with a small number of interpretable parameters, and their fidelity and limitations are well documented~\cite{gocmen2016,porteagel2020}. Concurrently, physics-informed and physics-guided machine learning have evolved into broadly applicable methodological frameworks for including physically consistent structure and constraints into data-driven models~\cite{raissi2019,karniadakis2021,willard2022}. Within wind energy, these approaches include interpretable wake parameterizations~\cite{howland2019}, physics-induced graph networks~\cite{park2019}, learned wake surrogates~\cite{ti2020}, and wake-informed forecasting~\cite{guo2022}. Other formulations use engineering knowledge of turbine subsystems to structure graph forecasters~\cite{yang2024tim} or combine physics-informed and data-driven predictors over a learned, time-varying turbine graph~\cite{zhao2026}. However, neither formulation explicitly addresses missing inputs. Nonetheless, three gaps remain. First, wake-based reconstruction of turbine-level inputs under structured outages remains insufficiently integrated with missing-data-tolerant forecasting. Second, bidirectional and spatial imputation
methods~\cite{cao2018brits,liao2022,pierrot2025} do not explicitly account for wake effects in reconstruction. These studies also do not jointly address causal wake-based reconstruction and strict separation between training-phase calibration and test-phase inference. Third, adaptation to missingness patterns alone does not quantify the reliability of reconstructed inputs, which depends on gap duration, wake conditions, and the availability of supporting observations. %

This paper addresses these gaps with a physics-guided forecasting framework designed to remain reliable when turbine-level measurements are unavailable. The framework substitutes physics-based spatial information for missing temporal information, propagates explicit reliability descriptors through the model, and preserves causality end to end. The main contributions of this paper are as follows:
\begin{enumerate}
    \item A causal physics-guided Kalman reconstruction framework
    is proposed for missing turbine-power observations under
    structured SCADA outages. Wake-based power estimates are
    included as Gaussian pseudo-measurements and combined
    with temporal predictions and available measurements through
    uncertainty-weighted updates. Reconstruction proceeds sequentially using parameters calibrated only on training data.

    \item A reliability-guided forecasting architecture is
    developed to explicitly account for the varying quality
    of reconstructed and forward-filled input. An adaptive
    gate combines these estimates using reliability descriptors
    and operating conditions. Reliability-weighted causal
    convolutions reduce the relative influence of low-confidence
    time steps, and normalization maintains a consistent scale of the resulting features.

    \item A dual physical--learned graph is developed to capture wake-based interactions and complementary spatial relationships among turbines. A differentiable Jensen--Park operator constructs the
    directed, time-varying physical graph from wind direction
    and turbine operating states. Its physical parameters are constrained within practical ranges and learned jointly with the forecasting network under a physics-consistency loss.
\end{enumerate}

The remainder of this paper is organized as follows. Section~\ref{sec:problem} formulates the forecasting problem under missing data. Section~\ref{sec:methodology} presents the proposed physics-guided framework. Section~\ref{sec:setup} describes the experimental setup, and Section~\ref{sec:results} presents the results and discussion. Section~\ref{sec:conclusion} concludes the paper.

\section{Problem Formulation}\label{sec:problem}
\begin{figure}[!t]
    \centering
    \includegraphics[width=\columnwidth]{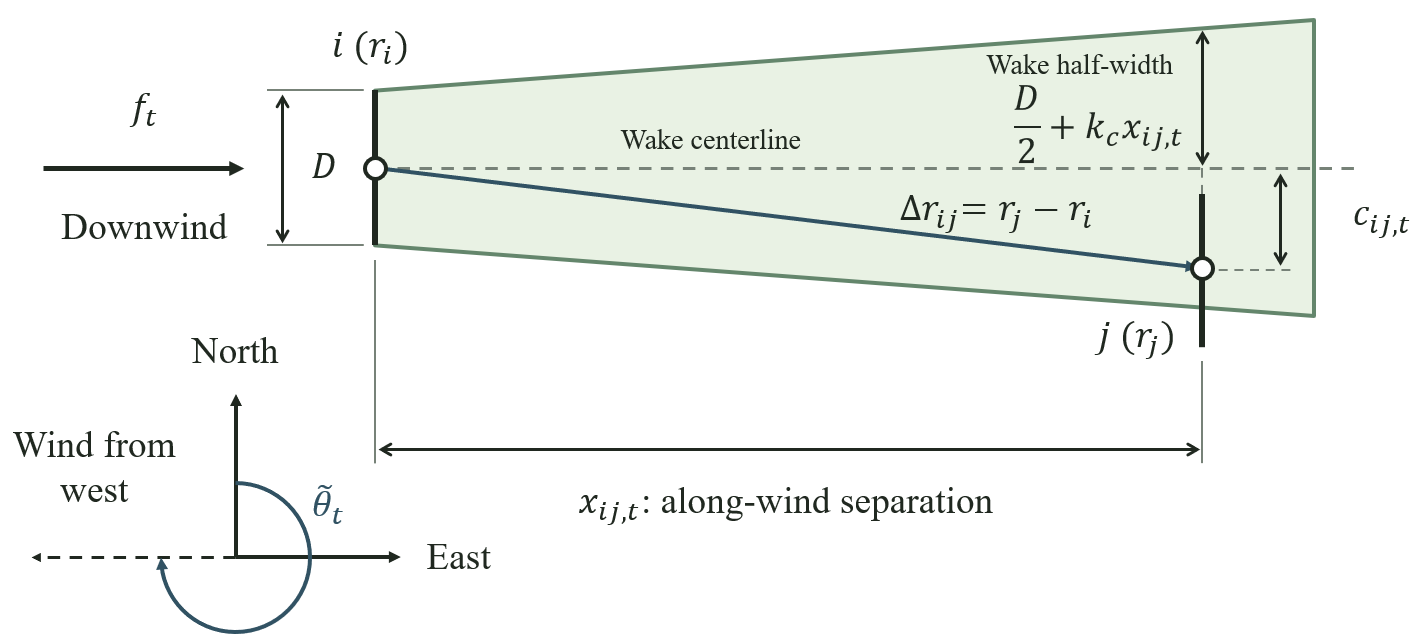}
    \caption{Schematic of turbine-pair wake geometry showing the along-wind separation $x_{ij,t}$, crosswind separation $c_{ij,t}$, and wake expansion from turbine $i$ toward turbine $j$. The shaded region represents the wake envelope.}
\label{fig:wake_geometry}
\end{figure}

Consider a wind farm of \(N\) turbines at known coordinates
\(\{\mathbf{r}_i\}_{i=1}^{N}\), whose pairwise wake geometry relative to
the free-stream wind direction is shown in Fig.~\ref{fig:wake_geometry}. Measurements are recorded at discrete time intervals of length \(\Delta\), which is set to 10 min here without loss of generality. For turbine \(i\), the electrical power output \(p_{i,t}\) is associated with an effective wind speed \(u_{i,t}\) and the yaw misalignment angle \(\psi_{i,t}\). Farm-level observations also include the mast-measured wind speed \(U_t^{\mathrm{mast}}\), the free stream wind direction \(\theta_t\), and the number of turbines connected to the grid \(n_t^{\mathrm{conn}}\). Data-quality indicators are provided via binary masks \(m_{i,t}^{p}\) and \(m_{i,t}^{u}\), which denote the validity of the corresponding measurements. Missing observations may arise either stochastically or in temporally correlated patterns; consequently, the missingness mechanism does not need to satisfy the assumption of completely random missing data.

At forecast time \(t\), let \(\mathcal{F}_t\) denote the causal information set comprising the available turbine orientations, together with all valid measurements and corresponding observation masks over the historical window $\{t-L+1,\ldots,t\}$,
where $L$ denotes the input-window length. The objective is to forecast the power output of  online turbines, denoted by \(\mathcal{N}_p\), across \(H\) future prediction horizon:
\begin{equation}
\widehat{p}_{i,t+h}=f_{\Theta,h}(\mathcal{F}_t),
\qquad i\in\mathcal{N}_p,\quad h=1,\ldots,H,
\label{eq:forecaster}
\end{equation}
where $\Theta$ denotes the trainable parameters of the forecasting framework,
and $f_{\Theta,h}$ may use only information available up to
time $t$; observations after the forecast origin cannot
be used for reconstruction or prediction. All
trainable parameters, normalization statistics, calibration
constants, and reconstruction parameters are estimated on
 the training split and then fixed for validation and test
samples.

Let $m_{i,t,h}^{y}\in\{0,1\}$ indicate that the target
$p_{i,t+h}$ is an original valid measurement. For the deterministic model, the forecasting problem is formulated as a masked empirical risk
\begin{equation}
\min_{\Theta}\;
\frac{
\displaystyle
\sum_{t\in\mathcal{T}_{\mathrm{tr}}}
\sum_{i\in\mathcal{N}_p}
\sum_{h=1}^{H}
m_{i,t,h}^{y}
\left(
p_{i,t+h}-\widehat{p}_{i,t+h}
\right)^2
}{
\displaystyle
\sum_{t\in\mathcal{T}_{\mathrm{tr}}}
\sum_{i\in\mathcal{N}_p}
\sum_{h=1}^{H}
m_{i,t,h}^{y}
},
\label{eq:masked_risk}
\end{equation}
where $\mathcal{T}_{\mathrm{tr}}$ denotes the valid forecast origins
in the training split. Thus, reconstructed or otherwise filled values may be used as model inputs but never as forecasting targets. The additional physics-consistency and operating-envelope terms used to
regularize this objective are introduced in
Section~\ref{sec:head}.

An auxiliary problem is the causal reconstruction of unavailable (offline) turbine
power. For $m_{i,t}^{p}=0$, the reconstructed value is written as
\begin{equation}
\widehat{p}_{i,t|t}
=
g_{\Phi}(\mathcal{F}_t),
\label{eq:filtering}
\end{equation}
where $g_{\Phi}$ uses only information available up to time $t$. The missing turbine-power state at time $t$ is reconstructed using only information available up to $t$; methods that require future observations are excluded. Reconstructed values may enter \eqref{eq:forecaster} only as inputs, and all reconstruction parameters are estimated only from the training data.

For probabilistic forecasting, $f_{\Theta,h}$ outputs conditional
quantiles and is trained using a masked pinball loss instead of the
masked squared-error loss. Prediction-interval coverage is evaluated
after training against the nominal coverage level.

\begin{figure*}[!t]
    \centering
    \includegraphics[width=\textwidth,
    height=0.27\textheight]
    {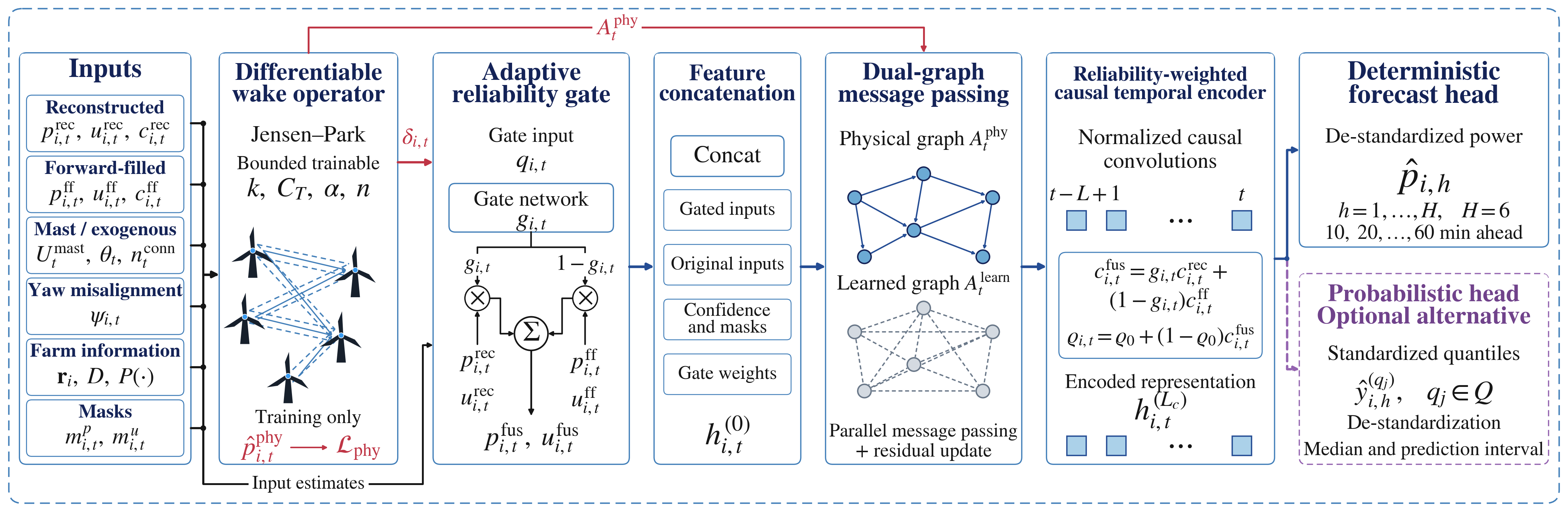}
    \caption{End-to-end forecasting network with adaptive
    reliability gating, dual graph message passing, and
    reliability-weighted causal temporal encoding. The dashed
    purple branch replaces the deterministic head in a
    separately trained probabilistic model.}
    \label{fig:forecasting_network}
\end{figure*}

\section{Methodology}
\label{sec:methodology}

The framework addresses missing SCADA observations through five
connected modules, as shown in Fig.~\ref{fig:forecasting_network}.
A differentiable Jensen--Park wake operator uses wind direction,
turbine layout, and available measurements to generate power
estimates and a wake graph. A causal Kalman filter (KF) combines
these estimates with temporal predictions and measurements to
reconstruct missing power and quantify uncertainty. Causal forward
filling (FFill) provides complementary estimates. An adaptive
reliability gate combines the reconstructed and forward-filled
inputs according to their reliability. Dual-graph message passing
then incorporates spatial information from the wake graph and a
learned graph into the gated representations. A reliability-weighted
causal temporal encoder aggregates the resulting sequences with
reduced influence from low-confidence steps, and a shared output
head produces multi-horizon power forecasts.

\subsection{Differentiable Wake Operator}
\label{sec:wake_operator}

The framework embeds a Jensen--Park wake model in the forecasting network. At each time step, the operator maps turbine geometry, wind direction, reference inflow, yaw misalignment, and operating status to a physics-based power estimate and a directed wake adjacency matrix. Deficit and power computations are continuous and differentiable with respect to trainable physical parameters, while the direction-dependent edge set is precomputed and fixed during optimization.

\subsubsection{Wake Geometry and Velocity Deficit}

Let $\mathbf{r}_i\in\mathbb{R}^{2}$ denote the position of turbine $i$ and $\theta_t$ the meteorological wind direction at time $t$. The direction is discretized in increments of $2^{\circ}$ as $\widetilde{\theta}_t=[2^{\circ}\operatorname{round}(\theta_t/2^{\circ})]\bmod 360^{\circ}$, with corresponding downwind unit vector $\mathbf{f}_t=[\cos(270^{\circ}-\widetilde{\theta}_t),\,\sin(270^{\circ}-\widetilde{\theta}_t)]^{\top}$. For the ordered turbine pair $(i,j)$, let $\Delta\mathbf{r}_{ij}=\mathbf{r}_j-\mathbf{r}_i$. The along-wind and crosswind separations are $x_{ij,t}=\Delta\mathbf{r}_{ij}^{\top}\mathbf{f}_t$ and $c_{ij,t}=|\Delta\mathbf{r}_{ij}-x_{ij,t}\mathbf{f}_t|_2$, respectively. Fig.~\ref{fig:wake_geometry} illustrates the turbine positions, wind direction, and along-wind and crosswind separations.

A directed wake edge from turbine $i$ to turbine $j$ is defined by
\begin{equation}
\mathcal{E}_{ij,t}
=
\mathbf{1}
\left\{
D<x_{ij,t}<16D
\;\land\;
c_{ij,t}<\frac{D}{2}+k_c x_{ij,t}
\right\},
\label{eq:wake_edge}
\end{equation}
where $D$ is the rotor diameter, $\mathbf{1}\{\cdot\}$ is the indicator
function, and $k_c=0.075$ is the fixed cone-expansion coefficient. The wake edge
sets and normalized downstream distances $x_{ij,t}/D$ are precomputed for each discretized wind direction.

The wake deficit conditioned by the operating-state from turbine $i$ to turbine $j$ and the resulting combined deficit in turbine $j$ are
\begin{equation}
\begin{aligned}
\widetilde{\delta}_{ij,t}
&=
o_{i,t}\mathcal{E}_{ij,t}
\frac{1-\sqrt{1-C_T}}
     {\left(1+2k x_{ij,t}/D\right)^2},\\
\delta_{j,t}
&=
\min
\left\{
\left(
\sum_{i=1}^{N}\widetilde{\delta}_{ij,t}^{\,2}
+\varepsilon_{\delta}
\right)^{1/2},
\,0.95
\right\},
\end{aligned}
\label{eq:wake_deficit}
\end{equation}
where $k$ is the wake-decay coefficient, $C_T$ the thrust coefficient, $N$ the number of turbines, and $\varepsilon_{\delta}=10^{-8}$ ensures numerical stability when there is no upstream wake contribution.

Let $m^{p}_{i,t}\in\{0,1\}$ denote whether measured power $p_{i,t}$ is reported and valid. Define the operating-state factor $o_{i,t}\in[0,1]$ as $\mathbf{1}\{p_{i,t}>1~\mathrm{kW}\}$ if $m^{p}_{i,t}=1$, and as $(\ell_{i,t}+\rho_t)/2$ otherwise. Here $\ell_{i,t}\in\{0,1\}$ is turbine $i$’s most recent observed state before $t$, with $\ell_{i,t}=\mathbf{1}\{p_{i,t}>1~\mathrm{kW}\}$ (and $0$ otherwise). The connectivity fraction is $\rho_t=n_t^{\mathrm{conn}}/N\in[0,1]$, where $n_t^{\mathrm{conn}}\in\{0,\ldots,N\}$ is the number of connected turbines among $N$. If connectivity is unavailable, set $\rho_t=0.9$.

\subsubsection{Physics-Based Power and Graph Weights}

The wake-adjusted inflow and corresponding physics-based power estimate at
turbine $j$ are calculated as
\begin{equation}
\widehat{u}_{j,t}
=
\alpha U_t(1-\delta_{j,t}),
\qquad
\widehat{p}^{\mathrm{phy}}_{j,t}
=
\mathcal{P}\!\left(\widehat{u}_{j,t}\right)\eta_{j,t},
\label{eq:physics_power}
\end{equation}
where $\alpha$ is the mast-to-farm inflow-transfer coefficient and
$\mathcal{P}(\cdot)$ is the wind turbine power curve.
Let $U_t^{\mathrm{mast}}$ be the mean of available mast-anemometer readings at time $t$. Define the completed mast inflow as $U_t=U_t^{\mathrm{mast}}$ when a valid reading exists, and $U_t=\mu_U^{\mathrm{tr}}$ otherwise, where $\mu_U^{\mathrm{tr}}$ is the training-set mean mast wind speed, fixed for validation and testing.

For online yaw measurement, the yaw-loss factor is $\eta_{j,t}=\left[\max\!\left(|\cos\psi_{j,t}|,\,0.2\right)\right]^n$, where $\psi_{j,t}$ is the yaw misalignment and $n$ is the yaw-loss exponent. If yaw measurement is unavailable, set $\eta_{j,t}=1$.

The pairwise deficits define the directed
physics adjacency matrix as
\begin{equation}
A^{\mathrm{phy}}_{ij,t}
=
\widetilde{\delta}_{ij,t}
\left(
\sum_{r=1}^{N}\widetilde{\delta}_{rj,t}
+\varepsilon_A
\right)^{-1},
\label{eq:physics_adjacency}
\end{equation}
where $A^{\mathrm{phy}}_{ij,t}$ denotes the message-passing weight from the source
turbine $i$ to the receiving turbine $j$ at time $t$, and $\varepsilon_A = 10^{-6}$
is introduced to ensure numerical stability. Thus, the graph topology is determined by the turbine spatial configuration and the prevailing wind direction, whereas the edge weights vary as a function of wake intensity and the turbines’ operational states.

\subsubsection{Bounded Physical Parameters}
The parameters $k$, $C_T$, $\alpha$, and $n$ are learned jointly
with the forecasting network. For each
$\xi\in\{k,C_T,\alpha,n\}$, we use
\begin{equation}
\xi=\xi_{\min}+(\xi_{\max}-\xi_{\min})\,\sigma(z_\xi),
\label{eq:bounded_parameters}
\end{equation}
where $\xi_{\min}<\xi_{\max}$ are fixed bounds,
$\sigma(z)=(1+e^{-z})^{-1}$, and $z_\xi\in\mathbb{R}$ is an
unconstrained trainable scalar.

The interval $k\in[0.02,0.12]$ spans typical Jensen
coefficients ($0.04$--$0.075$) and allows site-specific
tuning~\cite{katic1986,gocmen2016}. Likewise,
$n\in[1,4]$ covers representative yaw-loss exponents
 ($\sim1.4$--$3$)~\cite{porteagel2020,howland2019}.
The transfer interval $\alpha\in[0.85,1.25]$ allows deviations
around unity, consistent with
 $\alpha_0=0.985$; $\alpha$ is initialized to $1$.
The speed-independent $C_T$ is an effective coefficient rather than a wind-speed-specific manufacturer value. It is initialized at the calibrated value $0.70$ (Sec.~\ref{sec:setup_calib}) and bounded loosely
to $[0.40,0.95]$. Manufacturer thrust data, unavailable below $8.5$~m/s, inform the offline search range. The wider interval maintains $C_T<1$ to preserve the real-valued square-root term in \eqref{eq:wake_deficit}. %

\subsection{Physics-Guided State Reconstruction}
\label{sec:reconstruction}

\begin{figure}[!t]
    \centering
    \includegraphics[
        width=0.91\columnwidth,
        keepaspectratio
    ]{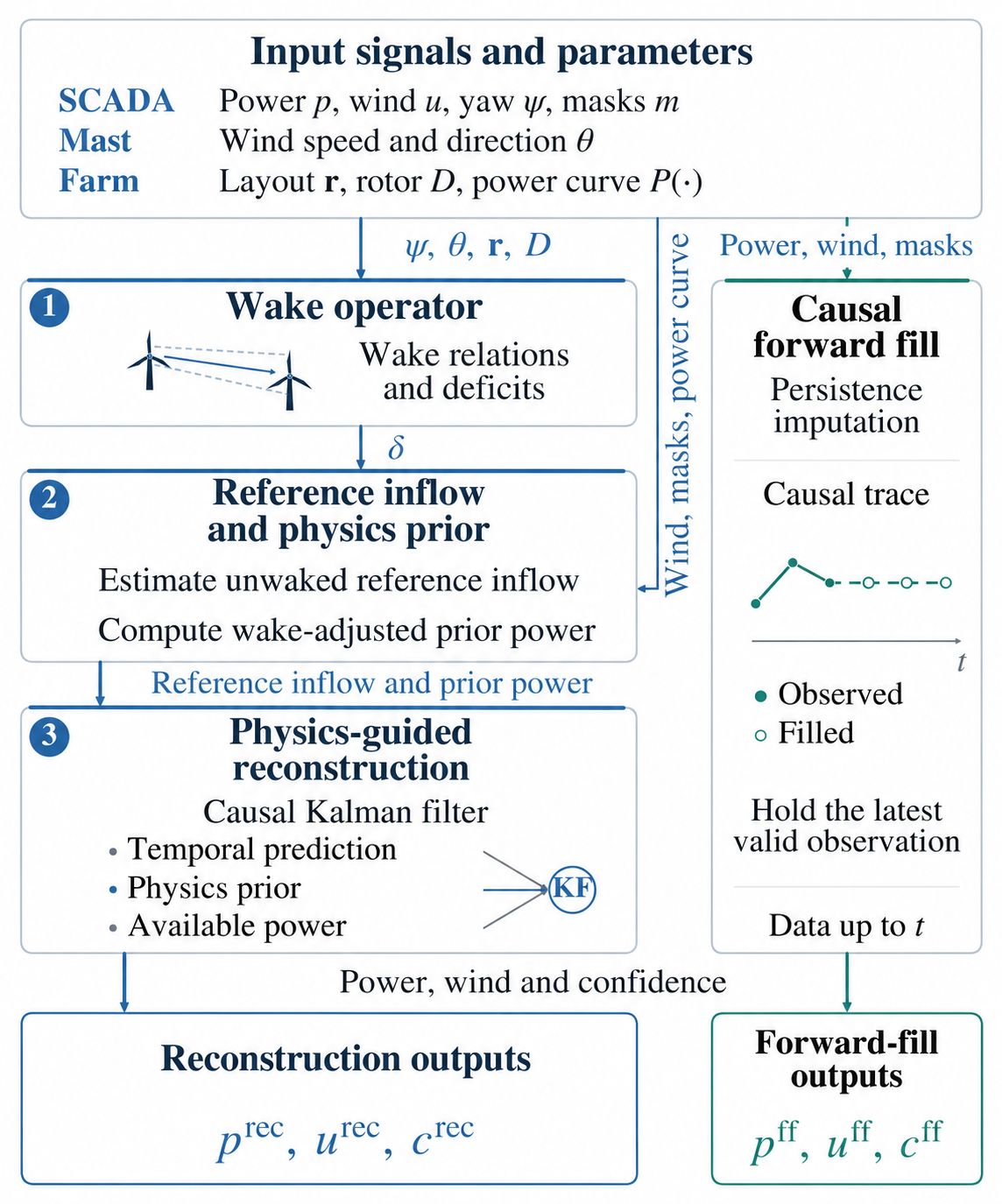}
    \caption{Causal preprocessing with physics-guided reconstruction,
forward filling, and reliability estimation using fixed
training-phase parameters.}
    \label{fig:preprocessing}
\end{figure}

Long SCADA outages reduce the temporal information available from
individual turbines. As summarized in Fig.~\ref{fig:preprocessing}, a wake-based power prior is combined with available measurements through a causal
Kalman filter, and forward filling provides a complementary
persistence-based estimate.

\subsubsection{Free-Stream Inflow Estimate}

At each time step, a farm-level reference inflow is estimated from valid measurements of turbines classified as unwaked by Eq.~\eqref{eq:wake_edge}. Let \(m_{i,t}^{u}\in\{0,1\}\) indicate whether the
nacelle wind-speed measurement \(u_{i,t}\) is available and valid, and define
\begin{equation}
\mathcal{I}^{\mathrm{fs}}_t
=
\left\{
i:m^{u}_{i,t}=1,\;
\sum_{\substack{j=1\\j\neq i}}^{N}\mathcal{E}_{ji,t}=0
\right\},
\qquad
\bar{u}_t
=
\frac{1}{|\mathcal{I}^{\mathrm{fs}}_t|}
\sum_{i\in\mathcal{I}^{\mathrm{fs}}_t}u_{i,t},
\label{eq:freestream}
\end{equation}
for $\mathcal{I}^{\mathrm{fs}}_t\neq\emptyset$. Let $\mathcal{T}^{\mathrm{fit}}_{\mathrm{tr}}$ represents the training time steps for which $\mathcal{I}^{\mathrm{fs}}_t\neq\emptyset$ and the
averaged mast wind speed $U_t^{\mathrm{mast}}$ is available. The array-to-mast transfer
factor is estimated by
\begin{equation}
\alpha_0 =
\left(\sum_{t\in\mathcal{T}^{\mathrm{fit}}_{\mathrm{tr}}}
U_t^{\mathrm{mast}}\bar{u}_t\right)
\Big/
\left(\sum_{t\in\mathcal{T}^{\mathrm{fit}}_{\mathrm{tr}}}
\bar{u}_t^{\,2}\right).
\label{eq:alpha_fit}
\end{equation}

The reference inflow and corresponding physics prior are
\begin{equation}
\begin{aligned}
U_t^{\mathrm{ref}}
&=
\begin{cases}
\alpha_0\bar{u}_t, & \mathcal{I}^{\mathrm{fs}}_t\neq\emptyset,\\
U_t, & \mathcal{I}^{\mathrm{fs}}_t=\emptyset,
\end{cases}
\quad
\widehat{p}^{\mathrm{phy,rec}}_{i,t}
&=\mathcal{P}\!\left[
U_t^{\mathrm{ref}}(1-\delta^{\mathrm{rec}}_{i,t})
\right].
\end{aligned}
\label{eq:recon_prior}
\end{equation}
where \(U_t\) represents the completed mast-derived inflow, equal to \(U_t^{\mathrm{mast}}\) when a valid mast measurement is available and to \(\mu_U^{\mathrm{tr}}\) otherwise. Here, \(\delta_{i,t}^{\mathrm{rec}}\) denotes the aggregate wake deficit at turbine \(i\), computed from \eqref{eq:wake_deficit} using the fixed parameters of the reconstruction wake model.

\subsubsection{Variance Estimation}
\label{subsec:noise_calibration}

The proposed reconstruction uses three variance parameters: \(Q_{\mathrm{phy}}\) for uncertainty in the physics-based prior, \(Q_{\mathrm{rw}}\) for random-walk variability, and \(R_b\) for the measurement variance. To prevent information leakage, all variance parameters are estimated exclusively from the training split and remain fixed during validation and testing.

Let \(m_{i,t}^{p}\in\{0,1\}\) indicates whether \(p_{i,t}\) is available and valid, and the physics prior residual is defined as \(e_{i,t}^{\mathrm{phy}}=p_{i,t}-\widehat{p}_{i,t}^{\mathrm{phy,rec}}\), where \(\widehat{p}_{i,t}^{\mathrm{phy,rec}}\) is obtained from the fixed reconstruction wake model. Let
\(\mathcal{I}_{\mathrm{phy}}^{\mathrm{tr}}\) contain the training pairs \((i,t)\) for which \(p_{i,t}\) is valid and all contemporaneous inputs
required to construct the physics prior are available. The physics-prior variance is
\begin{equation}
Q_{\mathrm{phy}}
=
\widehat{\operatorname{Var}}_{
\mathcal{I}_{\mathrm{phy}}^{\mathrm{tr}}}
\!\left(e_{i,t}^{\mathrm{phy}}\right),
\label{eq:qphy}
\end{equation}
where \(\widehat{\operatorname{Var}}[\cdot]\) denotes the sample variance
computed over the corresponding eligible training indices.

The random walk variance \(Q_{\mathrm{rw}}\) is estimated from adjacent valid power observations. Let
\(\mathcal{I}_{\mathrm{rw}}^{\mathrm{tr}}\) contain the training pairs
\((i,t)\) for which \(t-1\) and \(t\) are consecutive SCADA time stamps and \(m_{i,t-1}^{p}m_{i,t}^{p}=1\). Then

\begin{equation}
Q_{\mathrm{rw}}
=
\widehat{\operatorname{Var}}_{
\mathcal{I}_{\mathrm{rw}}^{\mathrm{tr}}}
\!\left(p_{i,t}-p_{i,t-1}\right).
\label{eq:qrw}
\end{equation}

A larger \(Q_{\mathrm{rw}}\) increases predicted-state uncertainty, which reduces the influence of past observations and increases reliance on the physics-based estimate during missing periods.

The variance of the physics-prior residuals may vary across the power curve
because the sensitivity of power to inflow is not constant. To account for
this variation, the farm-level reference-inflow values
\(U_t^{\mathrm{ref}}\) associated with the eligible training samples are
divided into \(B\) nonoverlapping intervals, denoted by
\(\{\mathcal{B}_b\}_{b=1}^{B}\). For each regime, \(\mathcal{I}_b^{\mathrm{tr}}=\left\{(i,t)\in\mathcal{I}_{\mathrm{phy}}^{\mathrm{tr}}: U_t^{\mathrm{ref}}\in\mathcal{B}_b\right\}\) denotes the corresponding eligible training residuals. The effective
update variance for regime \(b\) is then defined as
\begin{equation}
R_b
=
\max\!\left\{
R_0,\,
\lambda
\widehat{\operatorname{Var}}_{
\mathcal{I}_b^{\mathrm{tr}}}
\!\left(e_{i,t}^{\mathrm{phy}}\right)
\right\},
\qquad b=1,\ldots,B.
\label{eq:regime_R}
\end{equation}
where $R_0$ denotes the minimum sensor-noise variance and $\lambda$ specifies the fraction of the prior-residual variance attributed to measurement uncertainty. The resulting measurement uncertainty varies with the reference inflow.

\subsubsection{Causal Physics-Guided Kalman Filtering}
\label{subsec:causal_filtering}

For each turbine, a scalar physics-guided Kalman filter is applied in a
single forward pass over the chronological sequence. For notational brevity,
the turbine index \(i\) is suppressed throughout this subsection. Let \(x_t\)
denote the latent turbine-power state, and let \(\hat{x}_{t-1}\) and
\(V_{t-1}\) denote its posterior mean and variance, respectively, at time \(t-1\). At the first time index \(t_0\), the prior mean and variance are initialized from the physics-based power estimate as \(\bar{x}_{t_0}=\widehat{p}_{t_0}^{\mathrm{phy,rec}}\) and \(\bar{V}_{t_0}=Q_{\mathrm{phy}}\). For \(t>t_0\), the temporal evolution is modeled as \(x_t=x_{t-1}+\nu_t\), where \(\nu_t\sim\mathcal{N}(0,Q_{\mathrm{rw}})\). The variance of the resulting random-walk prediction is \(V_t^{\mathrm{rw}}=V_{t-1}+Q_{\mathrm{rw}}\).

Thus, the temporal prediction has mean \(\hat{x}_{t-1}\) and variance \(V_t^{\mathrm{rw}}\). The current physics-based estimate \(\widehat{p}_{t}^{\mathrm{phy,rec}}\) is treated as a Gaussian pseudo-measurement with variance \(Q_{\mathrm{phy}}\). The two estimates are combined by precision weighting under a conditional-independence assumption. Since both branches share any persistent wake-model error within a gap, \eqref{eq:fused_prior}
understates the fused variance~\cite{julier1997}; the estimate itself is unaffected. The resulting prior variance and mean are given by
\begin{equation}
\bar{V}_t
=
\left(
\frac{1}{V_t^{\mathrm{rw}}}
+
\frac{1}{Q_{\mathrm{phy}}}
\right)^{-1},
\qquad
\bar{x}_t
=
\bar{V}_t
\left(
\frac{\hat{x}_{t-1}}{V_t^{\mathrm{rw}}}
+
\frac{\widehat{p}_{t}^{\mathrm{phy,rec}}}
{Q_{\mathrm{phy}}}
\right).
\label{eq:fused_prior}
\end{equation}

Accordingly, the estimate with the smaller variance receives greater weight
in the fused prior. At any \(t\geq t_0\), when \(m_t^{p}=1\), the valid power observation
\(p_t\) is incorporated through the standard scalar Kalman measurement
update. The Kalman gain is \(K_t=\bar{V}_t/(\bar{V}_t+R_{b(t)})\). Here, \(R_{b(t)}\) is the effective update variance associated with the
reference-inflow interval containing \(U_t^{\mathrm{ref}}\), as defined in \eqref{eq:regime_R}. The posterior state estimate and the corresponding posterior variance are given by
\begin{equation}
\hat{x}_t
=
\bar{x}_t
+
K_t\left(p_t-\bar{x}_t\right),
\qquad
V_t
=
(1-K_t)\bar{V}_t.
\label{eq:kalman_update}
\end{equation}
When \(m_t^{p}=0\), no power-measurement update is performed, and the estimates remain $\hat{x}_t=\bar{x}_t$, and $V_t=\bar{V}_t$. Consequently, the reconstructed state at time \(t\) depends only on information available up to and including \(t\).

\subsubsection{Reconstruction Outputs and Network Inputs}
\label{subsec:reconstruction_outputs}

The reconstructed power at turbine $i$ and time $t$ is
defined as $p^{\mathrm{rec}}_{i,t}=\hat{x}_{i,t}$,
where $\hat{x}_{i,t}$ is the posterior estimate of
the latent turbine-power state. The reconstructed inflow retains the valid nacelle
wind-speed measurement when available and otherwise uses the wake-adjusted
reference inflow:
\begin{equation}
u_{i,t}^{\mathrm{rec}}
=
\begin{cases}
u_{i,t},
& m_{i,t}^{u}=1,\\[2pt]
U_t^{\mathrm{ref}}
\left(1-\delta_{i,t}^{\mathrm{rec}}\right),
& m_{i,t}^{u}=0.
\end{cases}
\label{eq:u_recon}
\end{equation}
Here, \(U_t^{\mathrm{ref}}\) is the farm-level reference inflow, and
\(\delta_{i,t}^{\mathrm{rec}}\) is the aggregate wake deficit at turbine
\(i\), evaluated from \eqref{eq:wake_deficit} using the fixed reconstruction
parameters.

In addition to the physics-guided estimates, the network receives
persistence-based inputs obtained by causal forward filling. For \(t>t_0\),
the power and inflow values are updated independently as
\begin{equation}
\begin{aligned}
p_{i,t}^{\mathrm{ff}}
&=
\begin{cases}
p_{i,t}, & m_{i,t}^{p}=1,\\
p_{i,t-1}^{\mathrm{ff}}, & m_{i,t}^{p}=0,
\end{cases}
\qquad
u_{i,t}^{\mathrm{ff}}
=
\begin{cases}
u_{i,t}, & m_{i,t}^{u}=1,\\
u_{i,t-1}^{\mathrm{ff}}, & m_{i,t}^{u}=0.
\end{cases}
\end{aligned}
\label{eq:causal_forward_fill}
\end{equation}
Thus, missing values are replaced with the most recent valid observation of the same variable, without using future information. The masks $m_{i,t}^{p}$ and $m_{i,t}^{u}$ indicate whether the original SCADA measurements are valid at time \(t\), which allows the network to distinguish observed values from reconstructed or forward-filled estimates.

To quantify the reliability of the power estimates, the posterior uncertainty associated with the Kalman-based reconstruction and the time elapsed since the most recent valid power observation are mapped to

\begin{equation}
c_{i,t}^{\mathrm{rec}}
=
1/\left(1+V_{i,t}/\widetilde{V}^{\mathrm{tr}}\right),
\qquad
c_{i,t}^{\mathrm{ff}}
=
1/\left(1+A_{i,t}/6\right).
\label{eq:confidences}
\end{equation}
Here, \(V_{i,t}\) is the posterior variance of the reconstructed power state,
and \(\widetilde{V}^{\mathrm{tr}}>0\) is the median of its positive values
over the reconstructed training split. %
The quantity
\(A_{i,t}\in\mathbb{N}_0\) is the number of ten-minute intervals elapsed
since the most recent valid power observation; equivalently,
\(A_{i,t}=0\) when \(m_{i,t}^{p}=1\) and increases by one at each subsequent
time step without a valid power measurement. Hence,
\(c_{i,t}^{\mathrm{ff}}=0.5\) after one hour without a new observation.
Both descriptors lie in \([0,1]\) and are interpreted as relative
reliability measures. %

\subsection{Adaptive Reliability Gating}
\label{sec:fusion}

The relative reliability of reconstructed and forward-filled estimates
varies with measurement availability and operating conditions. The
forecasting network in Fig.~\ref{fig:forecasting_network} uses a learned
gate to combine the corresponding power and inflow estimates for each
turbine at each time step.

The gate is conditioned on the reconstruction and forward-fill reliability
descriptors, the power-observation mask, and the current inflow and wake
conditions:
\begin{equation}
\mathbf{q}_{i,t}
=
\left[
c_{i,t}^{\mathrm{rec}},\,
c_{i,t}^{\mathrm{ff}},\,
m_{i,t}^{p},\,
\widetilde{U}_{t},\,
\delta_{i,t}
\right]^{\top}.
\label{eq:gate_input}
\end{equation}
Here, \(m_{i,t}^{p}\) is the power-observation mask,
\(\widetilde{U}_{t}=(U_t-\mu_U^{\mathrm{tr}})/s_U^{\mathrm{tr}}\) is the
completed mast-derived inflow standardized using the training-set mean and
standard deviation, and \(\delta_{i,t}\) is the aggregate wake deficit
computed by the differentiable wake operator in
\eqref{eq:wake_deficit}. The gate coefficient is obtained using a
single-hidden-layer multilayer perceptron:
\begin{equation}
g_{i,t}
=
\sigma\!\left[
\mathbf{w}_{2}^{\top}
\phi\!\left(
\mathbf{W}_{1}\mathbf{q}_{i,t}+\mathbf{b}_{1}
\right)
+b_{2}
\right],
\label{eq:reliability_gate}
\end{equation}
where \(\mathbf{W}_{1}\in\mathbb{R}^{16\times 5}\) and
\(\mathbf{b}_{1}\in\mathbb{R}^{16}\) are the trainable hidden-layer
weight matrix and bias vector, respectively, and
\(\mathbf{w}_{2}\in\mathbb{R}^{16}\) and \(b_{2}\in\mathbb{R}\)
are the trainable output-layer weight vector and bias, respectively.
The functions \(\phi(\cdot)\) and \(\sigma(\cdot)\) denote the
rectified-linear and logistic activation functions, respectively.
The hidden layer contains 16 units, and \(g_{i,t}\in(0,1)\)
represents the coefficient assigned to the physics-guided
reconstruction.

Let
\(\widetilde{p}_{i,t}^{\mathrm{rec}}\) and
\(\widetilde{p}_{i,t}^{\mathrm{ff}}\) denote the two power estimates
standardized using the same training-set power statistics. Similarly,
\(\widetilde{u}_{i,t}^{\mathrm{rec}}\) and
\(\widetilde{u}_{i,t}^{\mathrm{ff}}\) denote the corresponding inflow
estimates standardized using common training-set inflow statistics. A shared
gate is applied to the paired power and inflow estimates:
\begin{equation}
\begin{aligned}
\widetilde{p}_{i,t}^{\mathrm{fus}}
&=
g_{i,t}\widetilde{p}_{i,t}^{\mathrm{rec}}
+
\left(1-g_{i,t}\right)
\widetilde{p}_{i,t}^{\mathrm{ff}},\\
\widetilde{u}_{i,t}^{\mathrm{fus}}
&=
g_{i,t}\widetilde{u}_{i,t}^{\mathrm{rec}}
+
\left(1-g_{i,t}\right)
\widetilde{u}_{i,t}^{\mathrm{ff}}.
\end{aligned}
\label{eq:adaptive_fusion}
\end{equation}
Thus, \(g_{i,t}\) controls the contribution of the physics-guided estimates,
whereas \(1-g_{i,t}\) controls the contribution of the forward-filled
estimates.

No auxiliary loss is applied to \(g_{i,t}\). Instead, the gating parameters are
optimized end-to-end together with the forecasting network solely via the forecasting loss.
The fused estimates and \(g_{i,t}\) are concatenated with the original
candidate estimates, observation masks, and reliability descriptors to construct
the encoder input. Under this formulation, \(g_{i,t}\) is interpreted as a
condition-dependent mixing coefficient rather than as a calibrated probability.

\subsection{Dual Graph Message Passing}
\label{sec:topology}

Wake interactions among turbines depend on wind direction and turbine operating regimes. Accordingly, the forecasting framework integrates the time-varying physical graph generated by the wake operator with a complementary learned graph.

Let \(\mathbf{A}_{t}^{\mathrm{phy}}\in\mathbb{R}^{N\times N}\) denote the
physical adjacency matrix defined in \eqref{eq:physics_adjacency}, where
\([\mathbf{A}_{t}^{\mathrm{phy}}]_{ji}=A_{ij,t}^{\mathrm{phy}}\) quantifies
the influence of a source turbine \(i\) on a receiving turbine \(j\). The set of admissible physical connections is
specified by turbine layout and wind direction via
\(\mathcal{E}_{ij,t}\), while the associated edge weights are functions of the corresponding
wake contributions and the inferred operating states. As a result,
\(\mathbf{A}_{t}^{\mathrm{phy}}\) is directed, sparse, and time-varying.

Because the physical graph represents only wake-induced interactions, a
learned adjacency is introduced to capture additional spatial dependencies:
\begin{equation}
\mathbf{A}^{\mathrm{learn}}
=
\operatorname{softmax}_{\mathrm{row}}
\!\left[
\operatorname{ReLU}
\!\left(
\mathbf{E}_{\mathrm{r}}
\mathbf{E}_{\mathrm{s}}^{\top}
\right)
\right],
\label{eq:learned_adjacency}
\end{equation}
where $\mathbf{E}_{r},\mathbf{E}_{s}\in\mathbb{R}^{N\times d_e}$
are trainable receiver and source embeddings, respectively.

Let \(\mathbf{H}_{t}^{(\ell)}\in\mathbb{R}^{N\times d_{\ell}}\)
denote the node representations at graph layer \(\ell\). At each layer, spatial information is propagated through the physical and learned graphs in parallel:
\begin{equation}
\begin{aligned}
\mathbf{H}_{t}^{(\ell+1)}
&=
\mathbf{H}_{t}^{(\ell)}
+
\rho\!\Big(
\mathbf{A}_{t}^{\mathrm{phy}}
\mathbf{H}_{t}^{(\ell)}
\mathbf{W}_{\mathrm{phy}}^{(\ell)}
\\[-1pt]
&\hspace{4.6em}
+
\mathbf{A}^{\mathrm{learn}}
\mathbf{H}_{t}^{(\ell)}
\mathbf{W}_{\mathrm{learn}}^{(\ell)}
\Big),
\qquad \ell=0,1,
\end{aligned}
\label{eq:dual_channel}
\end{equation}
where \(\rho(\cdot)\) is the activation function, and
\(\mathbf{W}_{\mathrm{phy}}^{(\ell)}\) and
\(\mathbf{W}_{\mathrm{learn}}^{(\ell)}\) are trainable transformations for
the physical and learned graph branches, respectively. The two graph layers aggregate information from turbines connected in the physical and learned graphs, and the residual connection retains the original turbine representation.

\subsection{Confidence-Modulated Temporal Encoding}
\label{sec:encoder}

The node representations produced for each turbine are encoded along the time axis independently. Since the reliability of the combined inputs in Eq.~\ref{eq:adaptive_fusion} varies over time, the temporal encoder uses the corresponding reliability descriptor to adjust the contribution of each time step. A conventional temporal encoder treats all steps
identically and therefore propagates low-reliability entries with the same
influence as measured ones. The temporal encoder used here instead weights
each step by its estimated reliability, and preserves the causality and
scale of the encoded representation.

\subsubsection{Dilated Causal Temporal Encoder}

Let \(\mathbf{h}_{i,t}^{(0)}\in\mathbb{R}^{d_h}\) denote the node representation
of turbine \(i\) at time \(t\) obtained after graph message passing. For each
turbine, these representations are processed by \(L_c\) causal convolutional
layers. Each layer uses a kernel of size $K_c$ and a dilation factor \(d_{\ell}\). Accordingly, the
representation at time \(t\) is computed only from the preceding-layer representations $\left\{
\mathbf{h}_{i,t-sd_\ell}^{(\ell-1)}
\right\}_{s=0}^{K_c-1}$. Left-sided padding maintains the sequence length and ensures that only current and past information is used. The temporal extent of historical information that can influence the encoded representation is
\begin{equation}
R_c=
1+
(K_c-1)
\sum_{\ell=1}^{L_c}d_\ell.
\end{equation}

The dilation schedule is selected such that \(R_c\) covers the historical
input window without requiring a large undilated convolutional kernel.

\subsubsection{Reliability Weighting}

The reliability of each time step is determined from the confidence associated
with the reconstructed and forward-filled estimates. Since the gate
\(g_{i,t}\) controls their relative contribution in Eq.~\eqref{eq:adaptive_fusion},
the same coefficient is used to combine their confidence values:
\begin{equation}
c_{i,t}^{\mathrm{fus}}
=
g_{i,t}c_{i,t}^{\mathrm{rec}}
+
\left(1-g_{i,t}\right)c_{i,t}^{\mathrm{ff}}.
\label{eq:fused_confidence}
\end{equation}
The resulting confidence is then converted to the reliability weight
\begin{equation}
\varrho_{i,t}
=
\varrho_{0}
+
\left(1-\varrho_{0}\right)c_{i,t}^{\mathrm{fus}},
\qquad
\varrho_{i,t}\in[\varrho_{0},1],
\label{eq:rho_weight}
\end{equation}
where \(\varrho_{i,t}\in[\varrho_{0},1]\), with larger values indicating greater
relative reliability.

\subsubsection{Normalized Causal Convolution}

At temporal layer $\ell$, the reliability-weighted response is
\begin{equation}
\mathbf{n}_{i,t}^{(\ell)}
=
\sum_{s=0}^{K_c-1}
\mathbf{W}_{s}^{(\ell)}
\left(
\varrho_{i,t-sd_{\ell}}
\mathbf{h}_{i,t-sd_{\ell}}^{(\ell-1)}
\right).
\label{eq:weighted_conv_response}
\end{equation}
With mean reliability
$\bar{\varrho}_{i,t}^{(\ell)}
=K_c^{-1}\sum_{s=0}^{K_c-1}\varrho_{i,t-sd_{\ell}}$,
the normalized residual update is
\begin{equation}
\mathbf{h}_{i,t}^{(\ell)}
=
\mathbf{h}_{i,t}^{(\ell-1)}
+
\phi\!\left(
\frac{\mathbf{n}_{i,t}^{(\ell)}}
     {\bar{\varrho}_{i,t}^{(\ell)}}
+
\mathbf{b}^{(\ell)}
\right),
\label{eq:norm_conv}
\end{equation}
where $\mathbf{W}_{s}^{(\ell)}\in\mathbb{R}^{d_h\times d_h}$
and $\mathbf{b}^{(\ell)}\in\mathbb{R}^{d_h}$ are trainable
weights and biases, and $\phi(\cdot)$ denotes the
rectified-linear activation. The normalization is well
defined since $\bar{\varrho}_{i,t}^{(\ell)}\geq\varrho_0>0$
and recovers the standard convolution when all reliability
weights within the kernel are equal. Feature vectors are zero-padded on the left, with padded
reliability values set to that of the first time step in the
window. The final representation $\mathbf{h}_{i,L}^{(L_c)}$,
where $L$ is the final window index, is supplied to the
forecast head in Section~\ref{sec:head}.

\subsection{Forecast Head and Training Objective}
\label{sec:head}
Let $\mathcal{N}_{p}$ denote the set of turbines with available power measurements and $H$ the number of forecast horizons. For each turbine $i$, the encoded representation
$\mathbf{h}_{i,L}^{(L_c)}$ is mapped directly to all forecast horizons
through a shared affine layer as
$\widehat{\mathbf{y}}_{i}
=\mathbf{W}_{o}\mathbf{h}_{i,L}^{(L_c)}+\mathbf{b}_{o}
\in\mathbb{R}^{H}$,
where $\mathbf{W}_{o}\in\mathbb{R}^{H\times d_h}$ and
$\mathbf{b}_{o}\in\mathbb{R}^{H}$ are the trainable output weight matrix
and bias vector, respectively. This allows all horizons to be predicted simultaneously in a single forward
pass, without using previous predictions as inputs. The predicted values are then transformed from the standardized scale to
the original power scale as
$\widehat{p}_{i,h}
= s_{p}^{\mathrm{tr}}\widehat{y}_{i,h}
+ \mu_{p}^{\mathrm{tr}}$,
where $\mu_{p}^{\mathrm{tr}}$ and $s_{p}^{\mathrm{tr}}$ denote the mean
and standard deviation of the power measurements computed from the
training data, respectively.

Reconstructed and forward-filled values are used only as model inputs, and the forecast error during training is computed only for valid target measurements, as indicated
by \(m_{i,h}^{y}\in\{0,1\}\). Since the physical parameters are learned indirectly through the forecasting network, an additional physics-consistency loss is evaluated using valid power measurements in the input window. Let
\(\langle\cdot\rangle_m\) denote the mean over the entries specified by mask,
\(m\),
\begin{equation}
\hspace{-0.6em}
\mathcal{L}_{\mathrm{fc}}
=
\left\langle
(\widehat{y}_{i,h}-y_{i,h})^{2}
\right\rangle_{m^{y}},
\quad
\mathcal{L}_{\mathrm{phy}}
=
\left\langle
\left(
\frac{\widehat{p}^{\mathrm{phy}}_{i,t}-p_{i,t}}{P_{r}}
\right)^{2}
\right\rangle_{m^{p}},
\label{eq:losses}
\end{equation}
where \(P_r\) denotes the rated power. The physics-consistency loss directly
supervises the trainable parameters \(k\), \(C_T\), \(\alpha\), and \(n\)
using observed power measurements, rather than relying only on gradients
propagated through the forecasting network. This encourages the learned
physical parameters to remain consistent with the observed turbine behavior.

To discourage predictions outside the expected turbine operating range, an envelope penalty is defined as
\(\mathcal{L}_{\mathrm{env}}=P_{r}^{-2}\langle[(\widehat{p}_{i,h}-\beta
P_{r})^{+}]^{2}+[(-\widehat{p}_{i,h}-p_{0})^{+}]^{2}\rangle\), where \((z)^{+}=\max(z,0)\). Here, \(\beta P_r\) sets the upper power limit, and \(-p_0\) allows small negative power values when the turbine is not generating. No penalty is applied when the prediction remains within these limits. The total objective is
\begin{equation}
\mathcal{L}
=
\mathcal{L}_{\mathrm{fc}}
+\lambda_{\mathrm{phy}}\mathcal{L}_{\mathrm{phy}}
+\lambda_{\mathrm{env}}\mathcal{L}_{\mathrm{env}}
\label{eq:total_loss}
\end{equation}
where \(\lambda_{\mathrm{phy}}\) and \(\lambda_{\mathrm{env}}\) control the
contributions of the physics-consistency and envelope losses, respectively. The objective is minimized jointly over the forecasting network, reliability gate, graph embeddings, and trainable physical parameters in Eq.~\eqref{eq:bounded_parameters}.

\subsection{Probabilistic Extension}
\label{sec:quantile}

The framework produces deterministic multi-step forecasts. To quantify uncertainty, a separately trained probabilistic model replaces the final output layer with a quantile head over \(\mathcal{Q}=\{q_1,\ldots,q_J\}=\{0.05,0.25,0.50,0.75,0.95\}\), where \(J=|\mathcal{Q}|\).

For turbine \(i\) and horizon \(h\), the lowest quantile is predicted directly, and the remaining quantiles are obtained through cumulative nonnegative increments:
\begin{equation}
\begin{aligned}
\widehat{y}_{i,h}^{(q_1)}
&=
r_{i,h}^{(1)},\\
\widehat{y}_{i,h}^{(q_j)}
&=
\widehat{y}_{i,h}^{(q_{j-1})}
+
s\,\operatorname{softplus}
\!\left(r_{i,h}^{(j)}\right),
\quad j=2,\ldots,J,
\end{aligned}
\label{eq:quantile_head}
\end{equation}
where \(r_{i,h}^{(j)}\) denotes the raw output of the quantile head. The positive scale parameter is defined as \(s=\exp(\theta_s)\), where \(\theta_s\in\mathbb{R}\) is trainable. This formulation ensures non-crossing quantiles, and $s$ controls the overall interval width. The predicted quantiles are transformed to the original power scale using the mean and standard deviation of the training data.

The quantile head is trained using the pinball loss over valid target
values. For quantile $q_j$, define the prediction error as
$e_{i,h}^{(q_j)}=y_{i,h}-\widehat{y}_{i,h}^{(q_j)}$, where
$y_{i,h}$ is the standardized target power. The corresponding loss is
\begin{equation}
\mathcal{L}_{\mathrm{pb}}
=
\frac{1}{J}
\sum_{j=1}^{J}
\left\langle
\max\!\left\{
q_j e_{i,h}^{(q_j)},
(q_j-1)e_{i,h}^{(q_j)}
\right\}
\right\rangle_{m^y},
\label{eq:pinball}
\end{equation}
where $\langle\cdot\rangle_{m^y}$ denotes the mean over valid target
values. For probabilistic training, \(\mathcal{L}_{\mathrm{pb}}\) replaces the
deterministic forecast loss \(\mathcal{L}_{\mathrm{fc}}\) in
\eqref{eq:total_loss}. The physics-consistency and envelope losses are
retained, with the envelope penalty applied to the median forecast. The median quantile, \(q=0.50\), is used as a point forecast, and the
quantiles \(q=0.05\) and \(q=0.95\) define the nominal prediction interval of 90\%
.

\section{Experimental Setup}
\label{sec:setup}

\subsection{Dataset and Data Split}
\label{sec:setup_data}

The framework was evaluated using SCADA data from the N{\o}rrek{\ae}r Enge~II wind farm in Denmark~\cite{hansen2022scada}. The site has $N=42$ Nordtank NTK 300F turbines (300~kW each), with a 28~m rotor diameter and 30~m hub height. The dataset covers 22 December 1991 to 27 June 1993, with 10~min measurements. Each turbine reports nacelle wind speed and yaw angle; power is available for 40 of 42 turbines. The yaw data represents yaw misalignment, with 96.5\% of values within $\pm10^\circ$ across different wind directions. The angles were wrapped to $(-180^\circ,180^\circ]$ and used directly as $\psi_{j,t}$. Two meteorological masts measure wind speed and direction at two heights, and the dataset includes the number of grid-connected turbines. Turbine and mast locations are shown in Fig.~\ref{fig:supp_farm_layout} of the supplementary material.

Turbine power measurements have 71.7\% missing entries; supplementary Table~\ref{tab:supp_native} summarizes the native missingness structure. Data were split chronologically
into training, validation/test (70/15/15), with
 55,741/11,944/11,945 time steps;
 training ends 13 January 1993. All normalization, calibration, and filter-variance parameters were fit on the training set only. Reconstruction used
 8,421 time steps where
 turbine and mast measurements overlap; forecasting used
 the full dataset.

\subsection{Offline Physics Calibration}
\label{sec:setup_calib}
The power curve $\mathcal{P}(\cdot)$ was estimated from the measured turbine power and nacelle wind speed through binned regression applied to free-stream turbines. The parameter pair $(k, C_T)$ was determined through a grid search over $k \in [0.02, 0.12]$ and $C_T \in [0.35, 0.70]$, with the objective of minimizing the discrepancy between observed and simulated wake signatures. Here, the wake signature was defined as the sector-averaged ratio of waked to free-stream power as a function of wind direction. %

The search identified $k=0.07$ and $C_T=0.70$ as the best values, as reported in supplementary Table~\ref{tab:supp_calibration}. For $k=0.07$, increasing $C_T$ from 0.625 to 0.70 reduced the error from 0.093 to 0.085, and the best value occurred at the upper search limit. Limiting $C_T$ to the maximum manufacturer value of 0.63 increased the
error by about 9\%. Therefore, $C_T$ is treated as an effective parameter of the simplified wake model rather than a direct turbine property. These calibrated values are used to initialize the trainable $k$ and $C_T$; after joint training, $C_T$ converged to 0.64--0.67 across seeds, within the range supported by the manufacturer thrust data. The remaining physical parameters are initialized as $\alpha=1$ and $n$ at the midpoint of their allowed range.

Filter variance parameters were estimated from the training split. In Eq.~\eqref{eq:regime_R}, $B=6$ inflow intervals used thresholds of $0$, $5$, $7$, $9$, $11$, and $13$~m/s. The reference variance was $R_0=16$~kW$^2$ (standard deviation $4$~kW), and the scale factor was fixed at $\lambda=0.05$ to keep fitted variances near this level. Supplementary Table~\ref{tab:supp_variances} reports standard deviations ranging from $4.0$ to $6.0$~kW.

\subsection{Missingness Protocol and Evaluation}

Robustness was assessed by synthetically masking observed measurements in the original SCADA dataset. Three missing-data mechanisms were examined: (i) missing completely at random (MCAR), in which individual entries were masked independently; (ii) block outages, defined as contiguous, turbine-specific missing segments with exponentially distributed durations (mean 2~h) and a minimum length of two time steps; and (iii) turbine outages, in which all measurements from selected turbines were masked, with durations averaging 24~h and a minimum duration of 6~h. Power and nacelle wind-speed variables were masked jointly, whereas mast measurements remained fully observed. For the forecasting task, missingness rates of $\{0,0.25,0.50,0.65,0.80\}$ were evaluated; for the reconstruction task, rates ranged from 0.10 to 0.80. Each experimental condition was repeated for three random seeds, which governed both the generation of synthetic masks and model initialization. Reported performance corresponds to the mean across the three runs, with error bars denoting the minimum and maximum values observed over the three seeds.

Two evaluation conventions were used: reconstruction accuracy was computed only on withheld entries and forecast accuracy only on observed targets. %
Deterministic accuracy was measured by RMSE and MAE (kW), and robustness as the percent RMSE reduction versus each baseline. Probabilistic forecasts were evaluated by prediction interval coverage probability, mean interval width, and the MAE of the
median forecast.

\subsection{Baselines and Implementation}

The seven forecasting baselines included persistence,
long short-term memory (LSTM), dilated causal temporal
convolutional network (TCN), and graph neural network
(GNN) models. Each neural model was evaluated with causal
forward filling (FFill) and linear interpolation (Interp).
Reconstruction benchmarks included linear interpolation,
a temporal-only Kalman filter without the physics
pseudo-measurement, and the physics prior alone.

The proposed model used two graph layers combining the physical
wake graph and a learned adjacency, and the GNN baselines used
only learned adjacency. All models used $L=72$ input steps spanning 12~h
and jointly predicted $H=6$ future horizons. Results are
reported at 10, 30, and 60~min. Models were trained using Adam with
early stopping, and each experiment was repeated using three random
seeds. Complete architecture and training settings are provided in
Table~\ref{tab:supp_hyperparameters} of the supplementary material.

\section{Results and Discussion}
\label{sec:results}

\subsection{Physics-Guided Reconstruction}
\label{sec:res_recon}

Reconstruction RMSE on withheld entries was compared for linear interpolation, a temporal-only Kalman filter, and the proposed physics-guided filter under MCAR, block outages, and turbine outages. Fig.~\ref{fig:supp_recon} in the supplementary material presents the complete results. At 80\% synthetic missingness, interpolation yields 30.6, 62.0, and 93.9~kW, respectively, compared with 44.0, 81.0, and 108.7~kW for the temporal-only filter. The proposed filter attains 22.1, 23.1, and 23.9~kW, corresponding to reductions of 28\%, 63\%, and 75\% relative to interpolation. Its RMSE remains within 21.8--23.9~kW across all evaluated rates and patterns. The largest gains occur under structured outages, where the wake-informed prior uses available turbine and mast data to reconstruct missing information that temporal estimators cannot reliably recover

\subsection{Representative Reconstruction Episodes}
\label{sec:res_episodes}

\begin{table}[!t]
\centering
\caption{Per-episode test-mask reconstruction statistics (80\% masking, seed~0)}
\label{tab:episodes}
\footnotesize
\setlength{\tabcolsep}{4pt}
\begin{tabular}{@{}lcc@{}}
\hline
 & \textbf{Class A} & \textbf{Class B} \\
\hline
Qualifying episodes          & 391    & 293 \\
Proposed better than interp. & 96.9\% & 88.4\% \\
\multicolumn{3}{@{}l}{\emph{Median RMSE (kW)}}\\
\quad Interpolation          & 84.0   & 32.6 \\
\quad Temporal filter        & 97.9   & 40.9 \\
\quad Proposed               & 24.4   & 17.5 \\
Median improvement           & 71.5\% & 43.3\% \\
Interquartile range                    & 59.8--77.2 & 19.7--62.0 \\
\hline
\end{tabular}
\end{table}

\begin{figure}[!t]
    \centering
    \includegraphics[width=0.7\columnwidth]{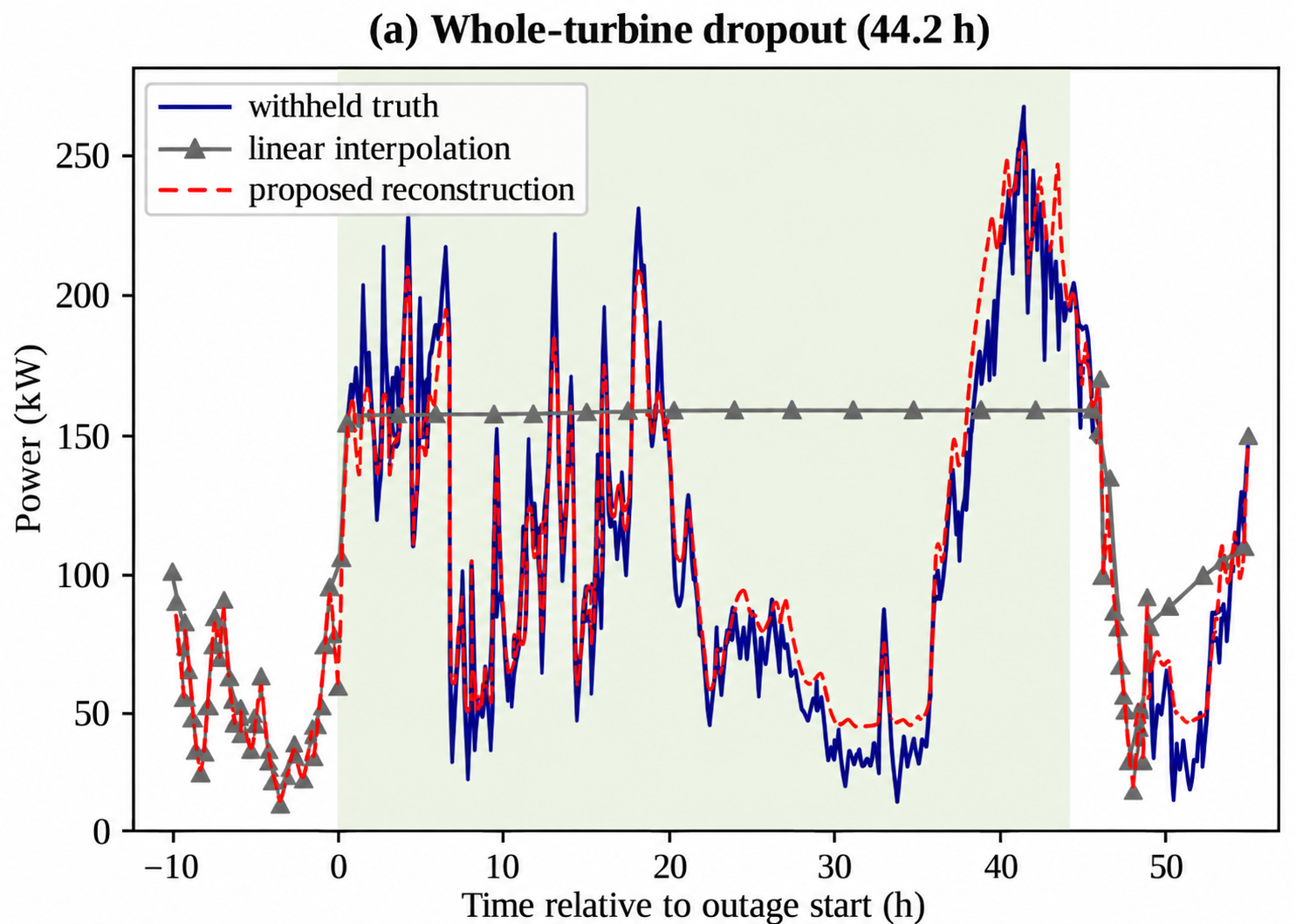}
    \caption{Representative reconstruction during a 44.2-h whole-turbine dropout.}
    \label{fig:turbine_dropout_case}

    \par\vspace{2mm}

    \includegraphics[width=0.7\columnwidth]{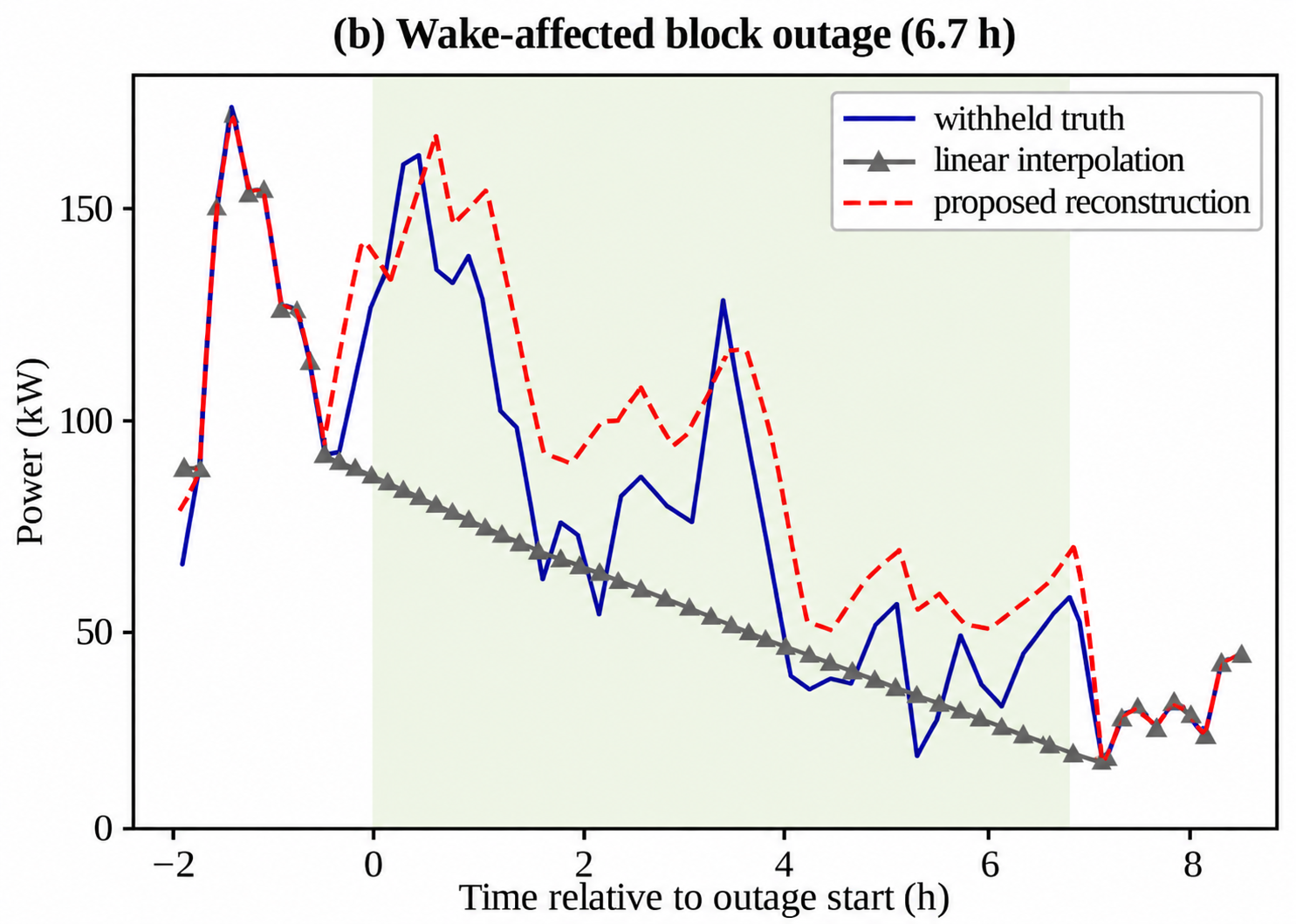}
    \caption{Representative reconstruction during a 6.7-h wake-affected block outage.}
    \label{fig:block_outage_case}
\end{figure}
Table~\ref{tab:episodes} summarizes all qualifying test episodes at 80\% synthetic missingness using seed~0. Class~A includes whole-turbine dropouts at wind speeds of at least 9~m/s, and Class~B includes block outages on wake-affected turbines at wind speeds of 6--9~m/s. Both classes include outages lasting at least 3~h. The proposed filter outperforms interpolation in 96.9\% of the 391 Class~A episodes and 88.4\% of the 293 Class~B episodes.

Figures~\ref{fig:turbine_dropout_case} and
\ref{fig:block_outage_case} present representative Class~A and
Class~B episodes, respectively, selected to yield near-median
percentage reductions in RMSE relative to interpolation.
For the 44.2-h turbine dropout shown in
Fig.~\ref{fig:turbine_dropout_case}, comparable endpoint power
 values result in an approximately time-invariant interpolated estimate. In contrast, the proposed filtering method reproduces the observed variability by incorporating a physics-informed prior that is updated at each time step using the available turbine and mast measurements. This approach reduces the RMSE by 71.9\%, from 78.0 to 21.9~kW.
For the 6.7-h wake-affected block outage shown in
Fig.~\ref{fig:block_outage_case}, the filter resolves peak
events that are not captured by interpolation, although it overpredicts power mid-gap. Consequently, the
 RMSE decreases by 41.3\%, from 39.0
to 22.9~kW.

\subsection{Forecast Accuracy at Nominal Conditions}
\label{sec:res_nominal}

\begin{table}[!t]
\centering
\caption{Test-split forecast accuracy without added missingness, reported as RMSE (kW; mean $\pm$ SD) over three random seeds.}
\label{tab:nominal}
\small
\begin{tabular}{lccc}
\hline
\textbf{Model} & \textbf{10 min} & \textbf{30 min} & \textbf{60 min} \\
\hline
Persistence     & 19.92 & 27.79 & 34.74 \\
LSTM-FFill      & 20.34 $\pm$ 0.10 & 26.73 $\pm$ 0.33 & 32.87 $\pm$ 0.45 \\
LSTM-Interp     & 20.66 $\pm$ 0.41 & 26.73 $\pm$ 0.42 & 32.97 $\pm$ 0.60 \\
TCN-FFill       & 20.07 $\pm$ 0.47 & 26.86 $\pm$ 0.50 & 33.28 $\pm$ 0.39 \\
TCN-Interp      & 20.37 $\pm$ 0.43 & 27.09 $\pm$ 0.61 & 33.39 $\pm$ 0.57 \\
GNN-FFill       & 19.24 $\pm$ 0.03 & 25.87 $\pm$ 0.41 & 32.55 $\pm$ 0.64 \\
GNN-Interp      & \textbf{18.85} $\pm$ 0.68 & \textbf{25.86} $\pm$ 0.38 & 32.63 $\pm$ 0.69 \\
Proposed        & 18.98 $\pm$ 0.66 & 26.02 $\pm$ 0.12 & \textbf{32.43} $\pm$ 0.45 \\
\hline
\end{tabular}
\end{table}

\begin{table}[!t]
\centering
\caption{Forecast robustness at 50\% and 80\% added missingness.
RMSE: mean $\pm$ standard deviation across three seeds.
Positive mean reductions favour the proposed framework.}
\label{tab:robust}
\setlength{\tabcolsep}{1pt}%
\renewcommand{\arraystretch}{1.0}

\resizebox{\columnwidth}{!}{%
\begin{tabular}{lccccccc}
\toprule
& & \multicolumn{3}{c}{Proposed RMSE (kW)} & \multicolumn{3}{c}{Reduction vs LSTM-Interp (\%)} \\
\cmidrule(lr){3-5}
\cmidrule(l){6-8}
Pattern & Rate & 10 min & 30 min & 60 min & 10 min & 30 min & 60 min \\
\midrule
Block & 50\% & $23.46\pm1.07$ & $28.77\pm0.35$ & $34.34\pm0.35$ & $+0.7$ & $+1.7$ & $+1.4$ \\
& 80\% & $28.08\pm1.30$ & $32.13\pm0.87$ & $36.86\pm0.56$ & $+5.3$ & $+5.4$ & $+5.6$ \\
\addlinespace[1pt]
Turbine & 50\% & $24.68\pm2.34$ & $29.79\pm1.68$ & $35.39\pm1.64$ & $+6.9$ & $+4.0$ & $+3.0$ \\
& 80\% & $28.17\pm2.53$ & $32.53\pm1.96$ & $37.60\pm1.81$ & $+17.4$ & $+12.2$ & $+8.8$ \\
\bottomrule
\end{tabular}%
}
\end{table}

Table~\ref{tab:nominal} summarizes forecast accuracy under nominal conditions, i.e., without additional missingness. The proposed framework attains mean RMSE values of 18.98, 26.02, and 32.43~kW at the 10-, 30-, and 60-min horizons, respectively, representing a 4.7--6.6\% reduction relative to the persistence baseline. Among the competing methods, the graph-based baselines yield the strongest performance: GNN-Interp exhibits slightly lower RMSE at the 10- and 30-min horizons, whereas the proposed model attains the lowest RMSE at 60~min. However, these differences lie within the standard deviation across random seeds; consequently, no statistically meaningful advantage is asserted under nominal conditions. With largely complete inputs, the learned graph adequately captures spatial dependencies, and the physics prior provides limited additional benefit. The proposed framework is therefore most beneficial under input degradation.

\subsection{Robustness to Missing Data}
\label{sec:res_robust}

Table~\ref{tab:robust} reports forecast RMSE under 50\% and 80\% added missingness for the two structured outage patterns, with LSTM-Interp used as a fixed reference. Complete results for all four missingness rates and three forecast horizons are provided in Table~\ref{tab:supp_robustness} and Fig.~\ref{fig:robustness} of the supplementary material, including comparisons with LSTM-Interp, LSTM-FFill, and GNN-Interp, each performing best in at least one setting. Under MCAR, the proposed framework shows no consistent advantage, with 10-min RMSE 8.2\% higher than LSTM-Interp at 80\% missingness. For block outages, RMSE reductions relative to LSTM-Interp are 0.7--1.7\% at 50\% missingness and 5.3--5.6\% at 80\% across the evaluated horizons. Whole-turbine outages yield corresponding reductions of 3.0--6.9\% and 8.8--17.4\%, with the largest gain at 10~min. These results indicate greater robustness to structured outages that disrupt recent temporal observations. An exploratory analysis of selected wake-aligned sectors in Fig.~\ref{fig:supp_regimes} further shows 8.6--11.2\% lower RMSE than the strongest baseline reported under total turbine outages with 80\% missingness.

\subsection{Probabilistic Forecasts}
\label{sec:res_prob}

\begin{table}[!t]
\centering
\caption{Prediction-interval terciles for the probabilistic extension (nominal 90\%) across three seeds, ranked by width within each seed.}
\label{tab:uncert}
\small
\begin{tabular}{lccc}
\hline
\textbf{Tercile} & \textbf{MPIW (kW)} & \textbf{MAE (kW)} & \textbf{PICP} \\
\hline
Narrow & 60.1  & 12.8 & 0.924 \\
Medium & 93.0  & 19.2 & 0.939 \\
Wide   & 139.1 & 27.1 & 0.953 \\
\hline
\end{tabular}
\end{table}

Table~\ref{tab:uncert} groups the prediction intervals by width. The median-forecast MAE increases from 12.8~kW for the narrowest intervals to 27.1~kW for the widest. Wider intervals therefore correspond to larger forecast errors. Coverage is 0.924--0.953, which is above the nominal level of 0.90 for all groups. The intervals are therefore slightly conservative.

\section{Conclusion}
\label{sec:conclusion}

This paper addressed turbine-level wind power forecasting when prolonged, structured SCADA outages eliminate the temporal information data-driven forecasters rely on. The
framework compensates for unavailable temporal observations using
physics-based spatial information. Specifically,
 a differentiable Jensen–Park wake operator
maps the available turbine and meteorological mast measurements to a causal power prior, a physics-guided Kalman filter then assimilates this prior with
 all extant observations. Subsequently, adaptive reliability gating, hybrid
 physics–learned graph-based message passing, and reliability-weighted
causal temporal encoding propagate both state estimates and associated
uncertainty within a multi-horizon forecasting architecture. All modules
are constrained to satisfy strict causality, and all calibration parameters are estimated
exclusively using the training split.

Evaluation on 18 months of data from a 42-turbine wind farm (71.7\% native power missingness) produced three findings. First, physics-guided reconstruction kept RMSE at 21.8--23.9~kW with up to 80\% added missingness; at 80\%, RMSE dropped 63\% for block outages and 75\% for whole-turbine outages versus linear interpolation. Second, during whole-turbine outages, forecasting RMSE improved by up to 17.4\% versus an LSTM using interpolated inputs. Third, the probabilistic extension yielded non-crossing quantiles and 90\% prediction intervals with 92--95\% empirical coverage, with wider intervals aligning with larger errors. Overall, direction-dependent wake physics improves power reconstruction and turbine-level forecasting under structured SCADA outages.

\phantomsection
\pdfbookmark[1]{References}{sec:references}

\clearpage
\setcounter{section}{0}
\setcounter{subsection}{0}
\setcounter{subsubsection}{0}
\setcounter{figure}{0}
\setcounter{table}{0}
\setcounter{equation}{0}
\renewcommand{\thesection}{S\arabic{section}}
\renewcommand{\thefigure}{S\arabic{figure}}
\renewcommand{\thetable}{S\arabic{table}}
\renewcommand{\theequation}{S\arabic{equation}}

\renewcommand{\theHsection}{supp.\arabic{section}}
\renewcommand{\theHsubsection}{supp.\arabic{section}.\arabic{subsection}}
\renewcommand{\theHsubsubsection}{supp.\arabic{section}.\arabic{subsection}.\arabic{subsubsection}}
\renewcommand{\theHfigure}{supp.\arabic{figure}}
\renewcommand{\theHtable}{supp.\arabic{table}}
\renewcommand{\theHequation}{supp.\arabic{equation}}

\twocolumn[{
  \begin{center}
    {\Large\bfseries Supplementary Material\par}
    \vspace{0.5em}
    {\large Physics-Guided Wind Power Forecasting With Causal State
    Reconstruction Under Structured SCADA Outages\par}
    \vspace{0.8em}
  \end{center}
}]
\pdfbookmark[0]{Supplementary Material}{supplementary-material}

\noindent
This supplement provides material omitted from the main manuscript for
compactness, arranged in the order in which the main text refers to it.
Section~\ref{sec:supp_dataset} describes the wind-farm layout and the
native missingness structure of the record.
Sections~\ref{sec:supp_calibration} and~\ref{sec:supp_variances} report
the wake-model calibration surface and the variance parameters of the
reconstruction filter. Section~\ref{sec:supp_training} lists the
architecture and training settings. Section~\ref{sec:supp_recon} gives
reconstruction performance across missingness rates, and
Sections~\ref{sec:supp_robustness} and~\ref{sec:supp_robust_figs} report
the complete forecast robustness results summarised in Table~\ref{tab:robust} of the
main manuscript and the operating-regime analysis. Equation numbers
cited without an ``S'' prefix refer to the main manuscript.

\section{Dataset: Layout and Native Missingness}
\label{sec:supp_dataset}

\begin{figure}[h]
    \centering
    \includegraphics[width=\columnwidth]{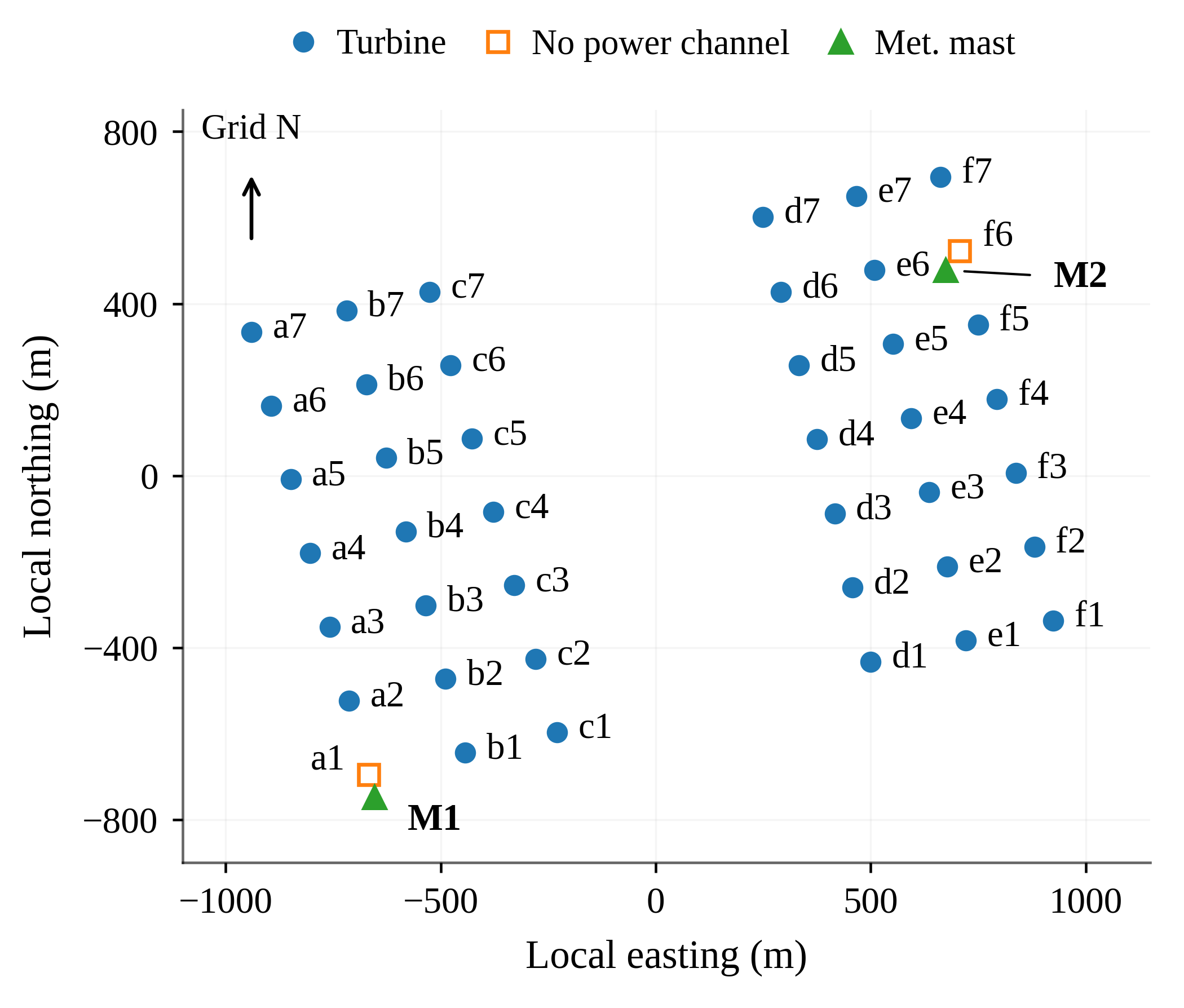}
    \caption{Layout of the N{\o}rrek{\ae}r Enge II wind farm.
    Circles denote turbines with power channels, open squares
    identify turbines a1 and f6 without power channels, and
    triangles denote meteorological masts M1 and M2.}
    \label{fig:supp_farm_layout}
\end{figure}

Fig.~\ref{fig:supp_farm_layout} shows the turbine and meteorological
mast locations for the site described in Section~\ref{sec:setup_data} of the main
manuscript. Power channels are available for 40 of the 42 turbines.

The synthetic missingness protocol used in the main manuscript reflects
the characteristics of the native SCADA record, summarized in
Table~\ref{tab:supp_native}. Native power missingness is predominantly
farm-wide rather than turbine specific. In the test split, 65.1\% of
the time steps contain no power measurements from any of the 40
power-reporting turbines. Only 34.8\% of the time steps contain missing
measurements from at most four turbines. Across the complete 553-day
record, no time step contains between 5 and 39 unavailable
turbine-power measurements. Thus, the native record is characterized
primarily by near-complete measurement availability or complete
farm-wide loss of turbine-power data.

Turbine-specific outages for which measurements from the surrounding
array remain available constitute only 0.78\% of the native missing
power entries. Nevertheless, the record contains 86 such outages
lasting at least 6~h, which includes four with durations exceeding 24~h.
These events provide the operating condition targeted by the proposed
framework, in which spatial information from available turbines can
support reconstruction of an unavailable turbine. Direct quantitative
evaluation on these native outages is not possible because the
corresponding turbine-power measurements are unobserved and therefore
provide no ground truth. The structured turbine-outage experiments
were consequently generated by masking originally observed
measurements while retaining observations from the remaining turbines.
This procedure reproduces the relevant missingness structure while
preserving ground truth for quantitative evaluation of reconstruction
accuracy.

\begin{table}[!t]
\centering
\caption{Distribution of time steps by the number of simultaneously
unavailable turbines, of the 40 units reporting power.}
\label{tab:supp_native}
\renewcommand{\arraystretch}{1.08}
\setlength{\tabcolsep}{6pt}
\footnotesize
\begin{tabular}{@{}lrrrr@{}}
\toprule
\multirow{2}{*}{\textbf{Turbines missing}} &
\multicolumn{2}{c}{\textbf{Full record}} &
\multicolumn{2}{c}{\textbf{Test split}} \\
\cmidrule(lr){2-3}\cmidrule(lr){4-5}
 & Steps & [\%] & Steps & [\%] \\
\midrule
0        & 10\,832 & 13.6 & 1\,496  & 12.5 \\
1--4     & 13\,307 & 16.7 & 2\,668  & 22.3 \\
5--39    & 0       & 0.0  & 0       & 0.0  \\
40 (all) & 55\,491 & 69.7 & 7\,781  & 65.1 \\
\midrule
Total    & 79\,630 & 100  & 11\,945 & 100  \\
\bottomrule
\end{tabular}
\end{table}

\section{Wake-Model Calibration Surface}
\label{sec:supp_calibration}

The offline wake-model parameters $(k,C_T)$ were calibrated on the
training split using a grid search. The search considered
$k\in[0.02,0.12]$ at intervals of 0.005 and
$C_T\in[0.35,0.70]$ at intervals of 0.025, resulting in 315 parameter
combinations. The optimal parameters were selected by minimizing the
root-mean-square discrepancy between the modeled and observed wake
signatures. Table~\ref{tab:supp_calibration} reports the calibration
error as a function of $C_T$ at the selected wake-decay coefficient.

The minimum calibration error with respect to $k$ occurs at
$k=0.07$ for all values of $C_T$ from 0.60 to 0.70, indicating that
the selected wake-decay coefficient remains stable over this range.
For $k=0.07$, increasing $C_T$ from 0.625 to 0.70 decreases the
calibration error from 0.0927 to 0.0849. The error decreases
monotonically over this interval and reaches its minimum at the upper
search bound. Thus, the selected value $C_T=0.70$ corresponds to a
boundary solution rather than an interior optimum.

The grid point $C_T=0.625$ is closest to the maximum
manufacturer-tabulated thrust coefficient of 0.63 and produces an
approximately 9\% higher calibration error than $C_T=0.70$. The
continued decrease in calibration error toward the upper search bound
indicates that the fitted $C_T$ compensates for approximations in the
simplified wake representation. Accordingly, $C_T$ is treated as an
effective parameter of the single-valued top-hat wake model rather
than as a direct estimate of the turbine thrust coefficient.

\begin{table}[!t]
\centering
\caption{Wake-signature misfit versus thrust coefficient at the optimal
wake-decay coefficient $k=0.07$ (training split).}
\label{tab:supp_calibration}
\renewcommand{\arraystretch}{1.08}
\setlength{\tabcolsep}{7pt}
\footnotesize
\begin{tabular}{@{}cc@{\hspace{18pt}}cc@{}}
\toprule
$C_T$ & Misfit & $C_T$ & Misfit \\
\midrule
0.350 & 0.1371 & 0.550 & 0.1031 \\
0.375 & 0.1326 & 0.575 & 0.0994 \\
0.400 & 0.1281 & 0.600 & 0.0960 \\
0.425 & 0.1236 & 0.625 & 0.0927 \\
0.450 & 0.1193 & 0.650 & 0.0898 \\
0.475 & 0.1151 & 0.675 & 0.0872 \\
0.500 & 0.1109 & \textbf{0.700} & \textbf{0.0849} \\
0.525 & 0.1069 &  &  \\
\bottomrule
\end{tabular}
\end{table}

\section{Reconstruction Filter Variances}
\label{sec:supp_variances}

All reconstruction-filter parameters are estimated exclusively from
the training split and remain fixed during validation and testing.
The inflow-transfer factor $\alpha_0$ in \eqref{eq:alpha_fit}, physics-prior variance
$Q_{\mathrm{phy}}$ in \eqref{eq:qphy}, and random-walk variance
$Q_{\mathrm{rw}}$ in \eqref{eq:qrw} are represented by scalar values. The
measurement variance $R_b$ in \eqref{eq:regime_R} is conditioned on the reference
inflow using $B=6$ intervals with boundaries at 0, 5, 7, 9, 11, and
13~m/s. Within each interval, $R_b$ is determined from the
physics-prior residual variance using $\lambda=0.05$, subject to a
minimum variance of $R_0=16$~kW$^2$. Intervals containing fewer than
200 training samples are assigned $R_0$. The resulting parameter
values are reported in Table~\ref{tab:supp_variances}.

The minimum variance $R_0$ applies to the three inflow intervals below
9~m/s. The 0--5~m/s interval contains only 16 eligible training
samples, whereas the scaled residual variances in the 5--7 and
7--9~m/s intervals are 7.7 and 13.9~kW$^2$, respectively, both below
$R_0$. For inflow speeds above 9~m/s, the residual-based variance
exceeds the prescribed minimum. Consequently, the corresponding
measurement standard deviation increases from 4.0 to 6.0~kW across
the inflow regimes, equivalent to approximately 1.3\%--2.0\% of the
300-kW turbine rated power.

\begin{table}[!t]
\centering
\caption{Variance parameters of the causal reconstruction filter,
estimated on the training split.}
\label{tab:supp_variances}
\renewcommand{\arraystretch}{1.08}
\setlength{\tabcolsep}{5pt}
\footnotesize
\begin{tabular}{@{}llcc@{}}
\toprule
\textbf{Parameter} & \textbf{Interval} &
\textbf{Variance} & \textbf{Std.\ dev.} \\
 & [m/s] & [kW$^2$] & [kW] \\
\midrule
Inflow transfer, $\alpha_0$          & --- & \multicolumn{2}{c}{0.985} \\
Physics prior, $Q_{\mathrm{phy}}$    & --- & 461.9 & 21.5 \\
Random walk, $Q_{\mathrm{rw}}$       & --- & 513.2 & 22.7 \\
Sensor-noise floor, $R_0$            & --- & 16.0  & 4.0  \\
Scale factor, $\lambda$              & --- & \multicolumn{2}{c}{0.05} \\
\midrule
\multirow{6}{*}{Measurement, $R_b$}
   & 0--5   & 16.0 & 4.0 \\
   & 5--7   & 16.0 & 4.0 \\
   & 7--9   & 16.0 & 4.0 \\
   & 9--11  & 27.8 & 5.3 \\
   & 11--13 & 32.7 & 5.7 \\
   & $>13$  & 36.0 & 6.0 \\
\bottomrule
\end{tabular}
\end{table}

\section{Architecture and Training Settings}
\label{sec:supp_training}

All forecasting models use a historical input window of 72 time steps
(12~h) at a 10-min sampling interval. Predictions are
generated jointly for six forecast horizons from 10 to 60~min
in 10-min increments. The main manuscript reports results at
the 10-, 30-, and 60-min horizons.

The forecasting comparison includes persistence and three
learning-based architectures: LSTM, dilated causal TCN, and GNN.
Each architecture is evaluated with two input-completion methods:
causal forward filling (FFill) and linear interpolation (Interp).
The resulting six learned models and persistence constitute the
seven forecasting baselines. Identical missingness masks and
observation-mask inputs are used across all models. For
reconstruction, the proposed physics-guided filter is compared
with linear interpolation, a temporal-only Kalman filter without
the physics pseudo-measurement, and the physics prior alone.

Physical edge sets and turbine separations are precomputed for
the 179 wind-direction bins represented in the record. Each bin
has a width of $2^\circ$, and the corresponding quantities are
indexed by wind direction at run time. The proposed model updates
the physical edge weights at each time step using the trainable
wake-decay coefficient $k$, thrust coefficient $C_T$, and turbine
operating states. Each direction bin therefore retains a fixed
edge set with time-varying weights. With turbines spaced almost
uniformly at 6.3 rotor diameters, the physical graph contains an
average of 15 directed edges among 1\,722 possible ordered pairs.
The corresponding graph density is approximately 0.9\%, and the
mean in-degree is 0.4.

The proposed model uses two graph layers that combine the physical
and learned adjacency matrices. The GNN baselines use only a learned
adjacency matrix. After temporal encoding, an external-attention
block refines the final node representation of the proposed model.
The attention query is formed from the node state and five physical
descriptors: the sine and cosine of wind direction, standardized
mast wind speed, turbine operating state, and incoming wake weight.
The query attends to 24 learned memory slots with a key dimension
of 32. The retrieved value is added to the node state, and the
resulting representation is layer-normalized before entering the
forecast head.

The proposed model and all learned baselines share the same
optimizer, network learning rate, batch size, epoch budget, and
training-window stride. Training uses Adam for a maximum of
15 epochs with a window stride of two time steps. A separate
learning rate is assigned to the physical parameters of the
proposed model. Early stopping is triggered when the validation
loss fails to improve for more than two consecutive epochs.
The model parameters from the epoch with the lowest validation
loss are restored. Each experiment is repeated with three random
seeds that control both the synthetic missingness masks and network
initialization. Table~\ref{tab:supp_hyperparameters} lists the
complete architecture and training settings.

\begin{table}[!t]
\centering
\caption{Architecture and training settings used in the experiments.}
\label{tab:supp_hyperparameters}
\renewcommand{\arraystretch}{1.08}
\setlength{\tabcolsep}{4.5pt}
\footnotesize
\begin{tabular}{@{}p{0.50\columnwidth} p{0.42\columnwidth}@{}}
\toprule
\textbf{Setting} & \textbf{Value} \\
\midrule
\multicolumn{2}{@{}l}{\textit{Data and horizons}} \\
Sampling interval & 10 min \\
Historical input window & 72 steps (12 h) \\
Forecast horizons & Six 10-min horizons \\
Reported horizons & 10, 30, and 60 min \\
\addlinespace[2pt]
\multicolumn{2}{@{}l}{\textit{Optimisation}} \\
Optimiser & Adam \\
Maximum epochs & 15 \\
Training stride & 2 steps \\
Early-stopping patience & 2 epochs \\
Batch size (all models) & 48 \\
Network learning rate (all models) & $10^{-3}$ \\
Physical-parameter learning rate & $5\times10^{-3}$ \\
Random seeds & 3 \\
\addlinespace[2pt]
\multicolumn{2}{@{}l}{\textit{Architecture}} \\
Node hidden dimension, $d_h$ & 48 \\
Learned-graph embedding dimension, $d_e$ & 8 \\
Graph layers & 2 \\
Reliability-gate hidden width & 16 \\
External-attention memory slots & 24 \\
External-attention key dimension & 32 \\
Reliability floor, $\varrho_0$ & 0.15 \\
Temporal encoder layers, $L_c$ & 4 \\
Temporal kernel size, $K_c$ & 3 \\
Temporal dilation factors & $\{1,3,6,24\}$ \\
Temporal receptive field & 69 steps \\
\addlinespace[2pt]
\multicolumn{2}{@{}l}{\textit{Loss}} \\
Physics-loss weight, $\lambda_{\mathrm{phy}}$ & 0.10 \\
Envelope-loss weight, $\lambda_{\mathrm{env}}$ & 0.01 \\
Upper envelope factor, $\beta$ & 1.05 \\
Negative-power allowance, $p_0$ & 5 kW \\
\addlinespace[2pt]
\multicolumn{2}{@{}l}{\textit{Hardware}} \\
Platform & Lenovo ThinkPad X1 Carbon Gen 13 Aura Edition \\
\bottomrule
\end{tabular}
\end{table}

\section{Reconstruction Performance Across Missingness Rates}
\label{sec:supp_recon}

\begin{figure}[!t]
\centering
\includegraphics[width=\columnwidth]{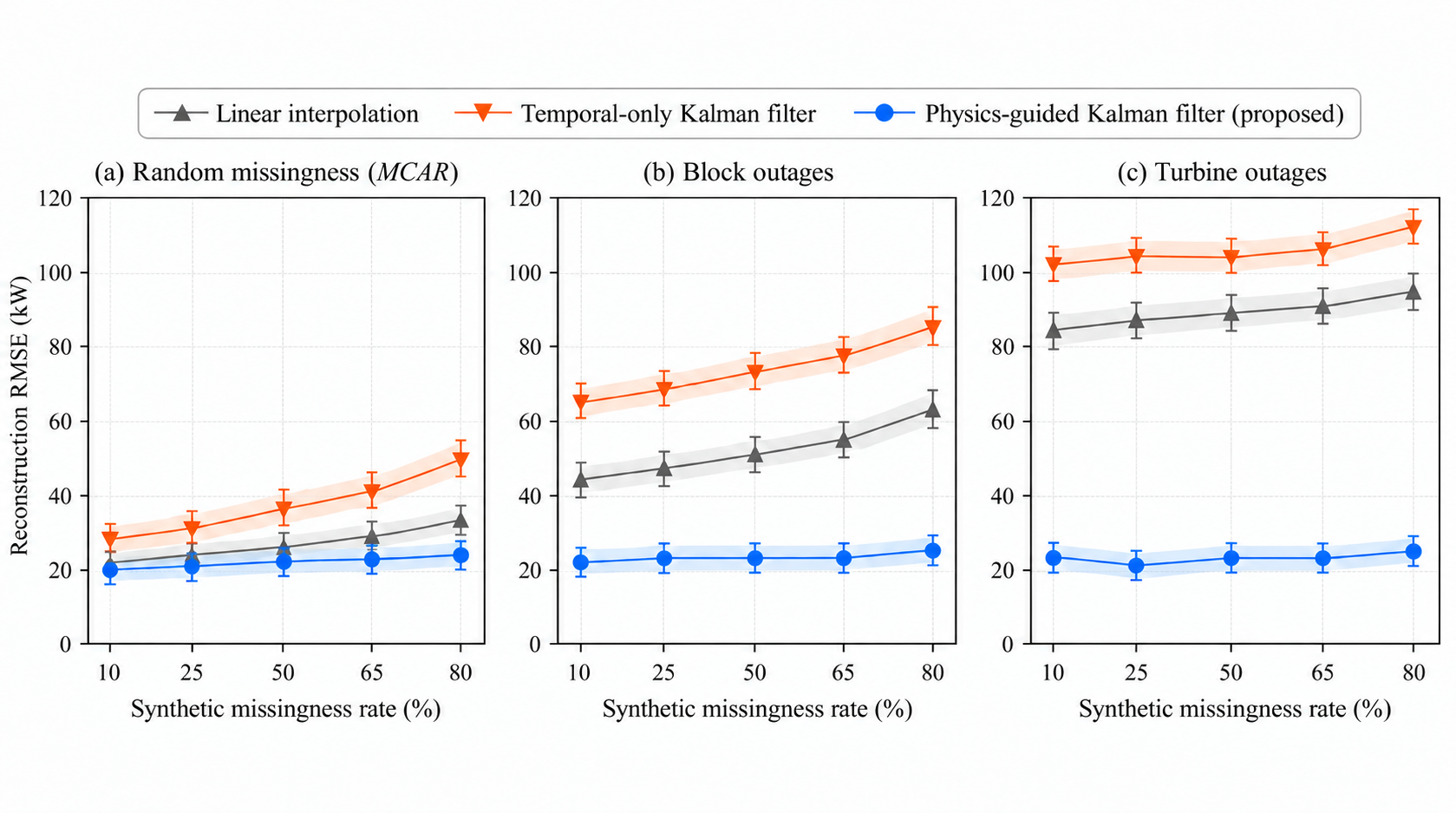}
\caption{Reconstruction RMSE on withheld power measurements versus
synthetic missingness rate under MCAR, block outages, and turbine
outages. Results are shown for linear interpolation, the temporal-only
Kalman filter, and the proposed physics-guided filter. Markers denote
means across three random seeds, and error bars span the corresponding
minimum and maximum values.}
\label{fig:supp_recon}
\end{figure}

Fig.~\ref{fig:supp_recon} presents reconstruction RMSE on withheld
power measurements across all evaluated synthetic missingness rates
and patterns. Results at 80\% missingness are discussed in Sec.~\ref{sec:res_recon}
of the main manuscript.

\section{Complete Robustness Results}
\label{sec:supp_robustness}

Table~\ref{tab:supp_robustness} reports the complete robustness results
for the three failure patterns at four added missingness rates and
forecast horizons of 10, 30, and 60~min. Evaluation uses a fixed set
of natively observed test targets across all missingness rates.
Among the seven evaluated baselines, LSTM-Interp, LSTM-FFill, and
GNN-Interp attain the lowest RMSE in 31, 3, and 2 of the 36 settings,
respectively. The table therefore retains these three baselines,
as in the main manuscript, without altering comparisons against
the strongest baseline in any setting.

RMSE for the proposed framework is reported as the mean $\pm$
standard deviation over three seeds. Relative margins denote the
percentage RMSE reduction against each baseline, calculated
separately for each seed and then averaged. Positive margins favor
the proposed framework. A dagger ($\dagger$) marks comparisons for
which the margin has the same sign in all three seeds. This
annotation identifies consistent gains or losses across the
evaluated runs and does not imply statistical significance.

\begin{table}[!t]
\centering
\caption{Robustness to added missingness on all test anchors. Proposed
RMSE in kW (mean $\pm$ SD over three seeds). Margins are mean percentage
RMSE reductions relative to each baseline, positive values favouring the
proposed framework; $^{\dagger}$ marks margins whose sign is the same in
all three seeds.}
\label{tab:supp_robustness}
\renewcommand{\arraystretch}{1.05}
\setlength{\tabcolsep}{4pt}
\footnotesize
\begin{tabular}{@{}llcrrr@{}}
\toprule
\multirow{2}{*}{\textbf{Rate}} & \multirow{2}{*}{\textbf{$h$}} &
\multirow{2}{*}{\textbf{Proposed}} &
\multicolumn{3}{c}{\textbf{Margin vs.\ baseline [\%]}} \\
\cmidrule(l){4-6}
 & [min] & [kW] & LSTM-I & LSTM-F & GNN-I \\
\midrule
\multicolumn{6}{@{}l}{\textit{Random missingness (MCAR)}}\\[1pt]
25\% & 10 & 20.04\,$\pm$\,0.76 & 3.8$^{\dagger}$ & 5.2$^{\dagger}$ & 0.9\phantom{$^{\dagger}$} \\
 & 30 & 26.49\,$\pm$\,0.35 & 1.5$^{\dagger}$ & 2.8$^{\dagger}$ & 0.3\phantom{$^{\dagger}$} \\
 & 60 & 32.65\,$\pm$\,0.24 & 1.0$^{\dagger}$ & 1.8$^{\dagger}$ & 1.7\phantom{$^{\dagger}$} \\
\addlinespace[1.5pt]
50\% & 10 & 22.26\,$\pm$\,1.03 & $-$3.4\phantom{$^{\dagger}$} & 1.3\phantom{$^{\dagger}$} & $-$1.2\phantom{$^{\dagger}$} \\
 & 30 & 27.93\,$\pm$\,0.41 & $-$1.9$^{\dagger}$ & 0.9\phantom{$^{\dagger}$} & $-$0.8\phantom{$^{\dagger}$} \\
 & 60 & 33.53\,$\pm$\,0.26 & $-$0.9\phantom{$^{\dagger}$} & 1.4\phantom{$^{\dagger}$} & 1.8\phantom{$^{\dagger}$} \\
\addlinespace[1.5pt]
65\% & 10 & 24.40\,$\pm$\,1.05 & $-$8.2$^{\dagger}$ & $-$1.6\phantom{$^{\dagger}$} & $-$3.6$^{\dagger}$ \\
 & 30 & 29.46\,$\pm$\,0.50 & $-$5.0$^{\dagger}$ & $-$0.7\phantom{$^{\dagger}$} & $-$2.4$^{\dagger}$ \\
 & 60 & 34.54\,$\pm$\,0.37 & $-$2.2$^{\dagger}$ & 1.0\phantom{$^{\dagger}$} & 1.3\phantom{$^{\dagger}$} \\
\addlinespace[1.5pt]
80\% & 10 & 27.42\,$\pm$\,1.23 & $-$8.2$^{\dagger}$ & 1.3\phantom{$^{\dagger}$} & $-$5.6$^{\dagger}$ \\
 & 30 & 31.83\,$\pm$\,0.52 & $-$5.3$^{\dagger}$ & 1.9\phantom{$^{\dagger}$} & $-$4.1$^{\dagger}$ \\
 & 60 & 36.20\,$\pm$\,0.29 & $-$0.9\phantom{$^{\dagger}$} & 3.8$^{\dagger}$ & 0.8\phantom{$^{\dagger}$} \\
\midrule
\multicolumn{6}{@{}l}{\textit{Block outages}}\\[1pt]
25\% & 10 & 20.76\,$\pm$\,0.84 & 2.8\phantom{$^{\dagger}$} & 4.9$^{\dagger}$ & 6.4$^{\dagger}$ \\
 & 30 & 26.96\,$\pm$\,0.20 & 1.8$^{\dagger}$ & 3.5$^{\dagger}$ & 3.8$^{\dagger}$ \\
 & 60 & 33.06\,$\pm$\,0.37 & 1.5$^{\dagger}$ & 3.0$^{\dagger}$ & 3.9$^{\dagger}$ \\
\addlinespace[1.5pt]
50\% & 10 & 23.46\,$\pm$\,1.07 & 0.7\phantom{$^{\dagger}$} & 5.7$^{\dagger}$ & 10.4$^{\dagger}$ \\
 & 30 & 28.77\,$\pm$\,0.35 & 1.7$^{\dagger}$ & 4.8$^{\dagger}$ & 6.8$^{\dagger}$ \\
 & 60 & 34.34\,$\pm$\,0.35 & 1.4$^{\dagger}$ & 4.3$^{\dagger}$ & 6.3$^{\dagger}$ \\
\addlinespace[1.5pt]
65\% & 10 & 25.82\,$\pm$\,1.57 & 1.3\phantom{$^{\dagger}$} & 8.4$^{\dagger}$ & 13.2$^{\dagger}$ \\
 & 30 & 30.46\,$\pm$\,0.90 & 2.9$^{\dagger}$ & 7.8$^{\dagger}$ & 9.3$^{\dagger}$ \\
 & 60 & 35.61\,$\pm$\,0.71 & 3.1$^{\dagger}$ & 7.1$^{\dagger}$ & 8.5$^{\dagger}$ \\
\addlinespace[1.5pt]
80\% & 10 & 28.08\,$\pm$\,1.30 & 5.3$^{\dagger}$ & 14.3$^{\dagger}$ & 17.2$^{\dagger}$ \\
 & 30 & 32.13\,$\pm$\,0.87 & 5.4$^{\dagger}$ & 13.1$^{\dagger}$ & 12.9$^{\dagger}$ \\
 & 60 & 36.86\,$\pm$\,0.56 & 5.6$^{\dagger}$ & 11.6$^{\dagger}$ & 11.4$^{\dagger}$ \\
\midrule
\multicolumn{6}{@{}l}{\textit{Turbine outages}}\\[1pt]
25\% & 10 & 21.69\,$\pm$\,1.69 & 3.0\phantom{$^{\dagger}$} & 0.3\phantom{$^{\dagger}$} & 15.1$^{\dagger}$ \\
 & 30 & 27.80\,$\pm$\,0.96 & 0.7\phantom{$^{\dagger}$} & 0.1\phantom{$^{\dagger}$} & 9.0$^{\dagger}$ \\
 & 60 & 33.79\,$\pm$\,1.15 & 0.7\phantom{$^{\dagger}$} & 0.1\phantom{$^{\dagger}$} & 6.8$^{\dagger}$ \\
\addlinespace[1.5pt]
50\% & 10 & 24.68\,$\pm$\,2.34 & 6.9$^{\dagger}$ & 7.5$^{\dagger}$ & 22.9$^{\dagger}$ \\
 & 30 & 29.79\,$\pm$\,1.68 & 4.0$^{\dagger}$ & 5.7$^{\dagger}$ & 16.1$^{\dagger}$ \\
 & 60 & 35.39\,$\pm$\,1.64 & 3.0\phantom{$^{\dagger}$} & 4.0$^{\dagger}$ & 12.1$^{\dagger}$ \\
\addlinespace[1.5pt]
65\% & 10 & 26.23\,$\pm$\,2.11 & 9.3\phantom{$^{\dagger}$} & 11.5\phantom{$^{\dagger}$} & 25.9$^{\dagger}$ \\
 & 30 & 31.00\,$\pm$\,1.64 & 5.6\phantom{$^{\dagger}$} & 9.2\phantom{$^{\dagger}$} & 18.9$^{\dagger}$ \\
 & 60 & 36.41\,$\pm$\,1.52 & 3.8\phantom{$^{\dagger}$} & 6.4\phantom{$^{\dagger}$} & 14.2$^{\dagger}$ \\
\addlinespace[1.5pt]
80\% & 10 & 28.17\,$\pm$\,2.53 & 17.4$^{\dagger}$ & 23.8$^{\dagger}$ & 29.8$^{\dagger}$ \\
 & 30 & 32.53\,$\pm$\,1.96 & 12.2$^{\dagger}$ & 19.5$^{\dagger}$ & 22.7$^{\dagger}$ \\
 & 60 & 37.60\,$\pm$\,1.81 & 8.8$^{\dagger}$ & 14.8$^{\dagger}$ & 17.9$^{\dagger}$ \\
\bottomrule
\end{tabular}
\end{table}

Under random missingness, gains at added rates of 50\% or higher
are not consistent across seeds, except against LSTM-FFill at
80\% missingness and the 60-min horizon. At 65\% and 80\%
missingness, LSTM-Interp achieves lower RMSE in all three seeds
at both the 10- and 30-min horizons. The corresponding mean
relative RMSE increase for the proposed framework reaches 8.2\%.

For block outages, RMSE reductions relative to all three baselines
are consistent across seeds at the 30- and 60-min horizons for
every evaluated missingness rate. At the 10-min horizon, this
consistency across all three baselines occurs only at 80\%
missingness, with mean reductions ranging from 5.3\% to 17.2\%.

Whole-turbine outages yield consistent gains over all three
baselines at the 10- and 30-min horizons with 50\% missingness.
At 80\% missingness, these gains extend to all three horizons;
mean RMSE reductions at the 10-min horizon range from 17.4\%
to 29.8\% across baselines. At 25\% and 65\% missingness, the
mean margins remain positive against all three baselines, but
only the improvements relative to GNN-Interp are consistent
across all three seeds.

\section{Forecast Robustness Curves and Operating Regimes}
\label{sec:supp_robust_figs}

\begin{figure}[!t]
    \centering
    \includegraphics[width=\columnwidth, height=0.45\textheight, keepaspectratio]
    {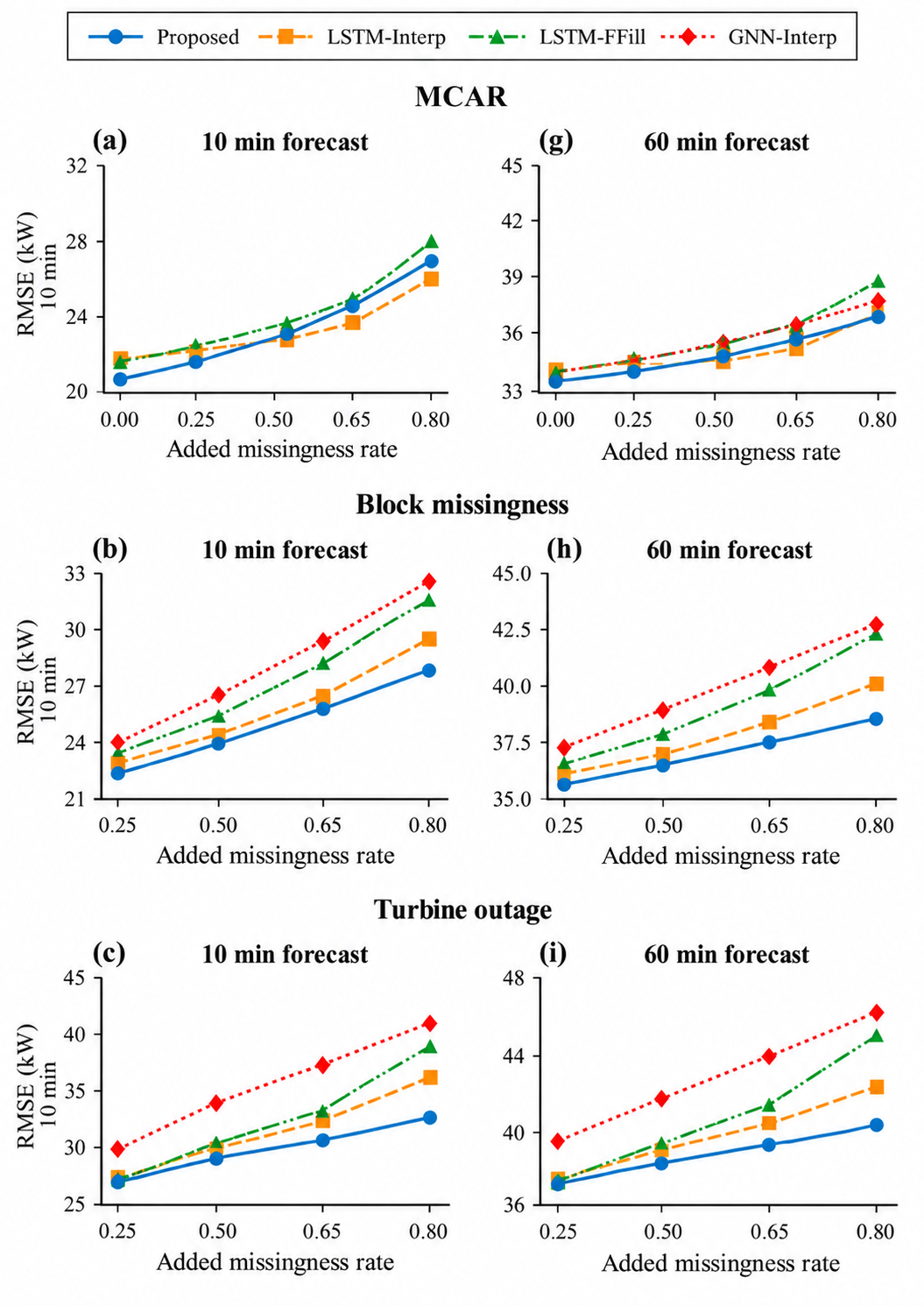}
    \caption{Forecast RMSE versus added missingness rate for MCAR,
block outages, and turbine outages at the 10- and 60-min horizons.
Curves show means over three seeds.}
    \label{fig:robustness}
\end{figure}

Fig.~\ref{fig:robustness} shows forecast RMSE across 25--80\% added
missingness at the 10- and 60-min horizons for the proposed framework
and the three reported baselines; the corresponding values, including
the 30-min horizon, are listed in Table~\ref{tab:supp_robustness}.

\begin{figure}[]
\centering
\includegraphics[width=\columnwidth]{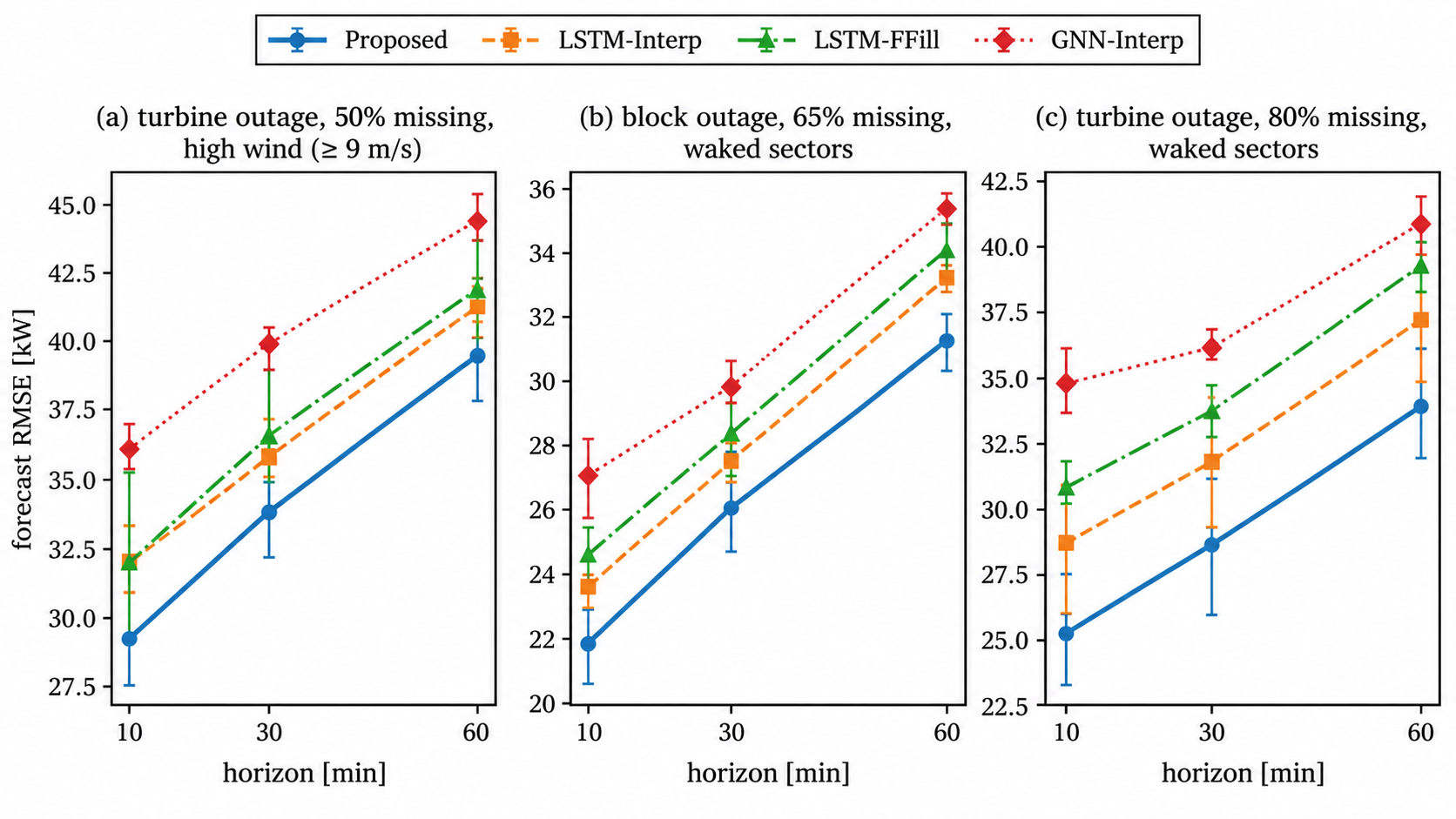}
\caption{Forecast RMSE for three operating regimes selected for
consistent improvement over all three reported baselines across seeds
and horizons. Markers show three-seed means; error bars show the range
across three seeds.}
\label{fig:supp_regimes}
\end{figure}

To examine when the framework is most effective, test cases were
grouped by operating condition and added missingness rate.
Fig.~\ref{fig:supp_regimes} shows the three conditions in which the
proposed framework achieves lower RMSE than all three reported
baselines in every seed at the 10-, 30-, and 60-min horizons. For
turbine outages at 50\% missingness and wind speeds of at least
9~m/s, reductions relative to the best reported baseline range from
3.8\% to 7.6\% across horizons. In wake-aligned sectors, they are
5.3--7.5\% for block outages at 65\% missingness and 8.6--11.2\% for
turbine outages at 80\%. Because these conditions were selected on
test-set performance, this analysis is exploratory; the pattern-level
results in Table~\ref{tab:robust} of the main manuscript and
Table~\ref{tab:supp_robustness} provide the broader assessment.

\end{document}